\documentclass[a4paper,fleqn]{cas-sc}
\hypersetup{hidelinks}
\usepackage[numbers]{natbib}
\usepackage[labelsep=period]{caption}
\usepackage{subcaption}
\usepackage{placeins}
\usepackage{flafter}
\usepackage{mathrsfs}
\usepackage{textcomp}

\renewcommand{\ttdefault}{lmtt}

\ExplSyntaxOn
\cs_gset:Npn \__first_footerline: { }
\cs_gset:Npn \__first_footerline_left: { }
\cs_gset:Npn \__first_footerline_right: { }
\ExplSyntaxOff
\newtheorem{theorem}{Theorem}
\newtheorem{proposition}[theorem]{Proposition}
\newproof{proof}{Proof}
\newdefinition{example}{Example}
\newdefinition{remark}{Remark}
\newdefinition{definition}{Definition}
\begin{document}
\let\WriteBookmarks\relax
\def\floatpagepagefraction{1}
\def\textpagefraction{.001}
\shorttitle{ }
\shortauthors{B. Yang et~al.}

\title[mode=title]{A unified wavelet-based boundary variation diminishing framework with characteristic-field-specific reconstruction for compressible flows}

\author[1,2,3]{Bing Yang}
\credit{Conceptualization, Methodology, Investigation, Software, Writing-original draft}

\author[1,2]{Xiaojing Liu}
\credit{Methodology, Software, Formal analysis}

\author[1,2]{Youhe Zhou}
\credit{Conceptualization, Methodology}

\author[3]{Feng Xiao}
\credit{Conceptualization, Methodology, Supervision, Writing-review and editing}

\author[1,2]{Jizeng Wang}
\cormark[1]
\ead{jzwang@lzu.edu.cn}
\cortext[cor1]{Corresponding author.}
\credit{Conceptualization, Methodology, Supervision, Funding acquisition, Writing-review and editing}

\affiliation[1]{organization={School of Civil Engineering and Mechanics, Lanzhou University},
city={Lanzhou}, postcode={730000}, state={Gansu}, country={China}}
\affiliation[2]{organization={Key Laboratory of Mechanics on Disaster and Environment in Western China
(Lanzhou University), Ministry of Education, Lanzhou University},
city={Lanzhou}, postcode={730000}, state={Gansu}, country={China}}
\affiliation[3]{organization={Department of Mechanical Engineering, Institute of Science Tokyo},
addressline={2-12-1 Ookayama, Meguro-ku}, city={Tokyo}, postcode={152-8550}, country={Japan}}

\begin{abstract}
We develop a wavelet-based boundary variation diminishing (BVD) framework for compressible flows that preserves accuracy
in smooth regions, sharply captures discontinuities, and improves the resolution of shear-layer structures. BVD
reconstruction selects among candidates by comparing total boundary variation (TBV). An interface-state error
decomposition shows that TBV measures jumps between reconstructed states while leaving the mean of the two
reconstruction errors at each interface unconstrained. Counterexamples combining high-order reconstruction with tangent
of hyperbola for interface capturing (THINC) show that smaller TBV can favor less accurate reconstructions in smooth
regions. To address this limitation, an independent multiresolution criterion combines the magnitudes of detail
coefficients with their interlevel decay to constrain where BVD comparisons are initiated in each characteristic field.
The reconstruction candidates and BVD stages are tailored to the distinct requirements of acoustic, contact, and shear
waves. In the shear field, the final BVD selections guide selective centering of the interface states to better resolve
vortical structures in shear layers. Numerical tests show that the scheme recovers the accuracy of its linear
counterparts while retaining sharp resolution of contact and shear discontinuities. Fourth-order convergence is obtained
for a nonlinear one-dimensional simple wave. Controlled double-shear-layer comparisons show that the nonoscillatory
acoustic candidate and selective shear-field centering both contribute to suppressing spurious vortices. The scheme
resolves finer slip-line roll-ups than conventional wavelet BVD and WENO5-Z. Comparisons with variants omitting either
multiresolution-based accuracy preservation or selective centering show that both treatments contribute to this gain in
effective resolution.
\end{abstract}

\begin{keywords}
\raggedright
Multiresolution analysis \sep wavelet upwind scheme \sep boundary variation diminishing \sep
characteristic-field-\linebreak specific reconstruction \sep selective shear-field centering \sep compressible flows
\end{keywords}

\maketitle
\hypersetup{pdfauthor={Bing Yang, Xiaojing Liu, Youhe Zhou, Feng Xiao, Jizeng Wang},
 pdfsubject={Wavelet-based boundary variation diminishing reconstruction for compressible flows}}

\section{Introduction}
\label{sec:Introduction}

The numerical simulation of compressible flows requires robust shock capturing, sharp resolution of contact and shear
discontinuities, and accurate representation of smooth structures over a wide range of scales~\cite{Shu2009}. Nonlinear
limiting and numerical dissipation can suppress shock-induced oscillations but also smear discontinuities and attenuate
small-scale structures. Accommodating these different requirements remains a central task in computational fluid
dynamics.

Total variation diminishing (TVD) schemes control oscillations through nonlinear flux or slope
limiters~\cite{Harten1983TVD,Toro2013}. Classical second-order TVD formulations retain their order in smooth monotone
regions but reduce to first order near smooth extrema, introducing excessive dissipation~\cite{Osher1984TVD}. To achieve
high-order accuracy throughout smooth regions, essentially nonoscillatory (ENO) schemes instead select locally smooth
reconstruction stencils~\cite{HARTEN1987,Shu1989ENO}. Weighted ENO (WENO) schemes combine candidates through nonlinear
weights derived from smoothness indicators~\cite{Liu1994,JiangShu1996}. Weights associated with less smooth stencils are
reduced, while the optimal linear values are recovered in smooth regions. WENO-M and WENO-Z improve this recovery near
critical points by mapping the nonlinear weights and introducing a global smoothness indicator,
respectively~\cite{Henrick2005,Borges2008}.

Although these developments improve smooth-region accuracy, WENO reconstruction can still smear contact discontinuities
and exhibit less favorable spectral resolution than its linear counterpart~\cite{JiangShu1996,Deng2019,Fu2016}. Targeted
ENO (TENO) schemes discard nonsmooth candidates and recover the optimal linear reconstruction when all substencils are
retained. This provides low dissipation over the low- to intermediate-wavenumber range while maintaining shock-capturing
capability~\cite{Fu2016,Fu2019}. However, contact smearing can persist~\cite{Deng2019}. This motivates combining
accurate linear reconstructions with nonlinear candidates specifically designed for sharp transitions.

Boundary variation diminishing (BVD) reconstruction selects candidates by comparing total boundary variation (TBV),
defined as the sum of the absolute jumps between reconstructed states at the two cell
boundaries~\cite{Sun2016,Deng2019}. This criterion is motivated by the central--dissipative form of approximate Riemann
fluxes, in which the state jump enters the dissipative term~\cite{Sun2016}. Reducing this jump can therefore reduce the
associated numerical dissipation. Multistage BVD formulations combine a high-order linear upwind reconstruction with
tangent of hyperbola for interface capturing (THINC) candidates of different
steepness~\cite{Deng2019,Deng2020,Ruan2020}.

The high-order and THINC candidates serve different purposes. Retaining the high-order candidate gives spectral
properties close to those of the underlying linear reconstruction. Near discontinuities, THINC provides a
compact monotone profile that limits numerical smearing. Contact transitions within approximately three cells have
been reported for representative BVD schemes~\cite{Deng2019,Deng2020}. A conservative wavelet BVD formulation uses the
spectral resolution and inherent low-pass filtering of asymmetric interpolating wavelet upwind
discretization~\cite{Yang2025AMS}. These properties motivate using wavelet--THINC reconstruction to resolve smooth
structures while maintaining sharp contact and shear discontinuities.

Nevertheless, characteristic-wise BVD can introduce excessive dissipation or noisy solutions when the same candidate
configuration is applied independently to every field~\cite{Deng2019,Siengdy2020}. In physical space, excessive
low-order THINC selection near continuous but nondifferentiable transitions has also produced nonphysical
disturbances~\cite{Li2026BVDP}. These observations motivate examining the information contained in TBV, as well as the
choice of candidates.

TBV measures interfacial disagreement rather than the errors of the reconstructed states relative to the exact interface
value. A smaller TBV can therefore favor a less accurate candidate even in a smooth region. The counterexamples below
establish this limitation for actual wavelet--THINC and polynomial--THINC candidates. The subsequent simple-wave and
isentropic-vortex tests assess the effect on solution accuracy. BVD selection should therefore preserve the accuracy of
the high-order reconstruction in smooth regions. Reducing interface jumps to limit numerical dissipation does not, by
itself, ensure that the more accurate candidate is selected.

An assessment of local smoothness that is independent of TBV can help preserve the high-order candidate. In cell-average
multiresolution (MR) analysis, detail coefficients measure errors in predicting fine-level averages from coarser-level
data~\cite{Harten1995CPAM,Harten1996SIAM}. Their magnitudes and interlevel decay reflect local regularity and the order
of the conservative prediction operator. Details decrease rapidly in sufficiently resolved smooth regions, whereas those
near a function jump can remain comparable to its amplitude~\cite{Harten1994JCP,Harten1995CPAM,Harten1997}. Thresholding
these coefficients supports data compression and adaptive computation in finite-volume, discontinuous Galerkin, and
wavelet collocation methods~\cite{Cohen2003,Vasilyev2000,Hovhannisyan2014,Castro2016,Yang2024EML}. 

Multiresolution information has also been used to control reconstruction and numerical dissipation. Harten's simplified
ENO schemes use MR indicators to switch between high-order linear and ENO reconstructions on a given
grid~\cite{Harten1994JCP,BihariHarten1995}. Sj\"ogreen and Yee~\cite{SjogreenYee2004} estimate local regularity from
wavelet coefficient decay to control the nonlinear dissipation added to a high-order base scheme. Costa and
Don~\cite{CostaDon2007} use MR indicators to switch between spectral and WENO subdomains, while Vuik and
Ryan~\cite{VuikRyan2014} use a multiwavelet troubled-cell indicator to restrict DG limiting to detected regions. These
studies establish MR assessment as a basis for both adaptive computation and selective nonlinear treatment.

The reconstruction must also account for the characteristic structure of the Euler equations. The acoustic
characteristic fields are genuinely nonlinear: compressive waves can steepen into shocks, whereas expansive waves form
rarefactions. Their reconstruction must resolve smooth disturbances and suppress oscillations near steep fronts. The
contact and shear characteristic fields are linearly degenerate and propagate at the normal fluid
velocity~\cite{Toro2013}. They transport entropy and tangential-velocity variations, respectively, and support both
smooth profiles and discontinuities. Excessive numerical dissipation attenuates smooth variations and broadens jumps.
These different properties motivate choosing the reconstruction candidates and BVD stages separately for each
characteristic field.

Several studies have explored field-specific reconstruction. Chamarthi et al.~\cite{Cham2023} developed a
wave-appropriate framework combining shock and contact sensors with selective nonlinear limiting.
Chamarthi~\cite{Cham2025} subsequently used a contact sensor based on the Jiang--Shu smoothness indicator to guide
THINC reconstruction in the contact field, while applying monotonicity-preserving (MP) reconstruction in the acoustic
fields. Zhang and Shen~\cite{Shen2025} combined acoustic-field WENO with
$\mathrm{P_4T_2\text{-}BVD}$ reconstruction in the linearly degenerate fields. This retained the sharp contact and
short-wavelength resolution of BVD while suppressing oscillations observed with the original polynomial-based scheme.
These approaches demonstrate the benefit of adapting nonlinear reconstruction to the wave family.

The treatment of the shear field requires particular care. In viscous flows without interfacial slip, momentum diffusion
smooths tangential-velocity jumps into continuous profiles, although steep gradients may persist~\cite{Batchelor2000}.
Inviscid Euler flow supports both smooth shear layers and discontinuous slip lines. Resolving both requires limited
dissipation for smooth structures and a nonlinear nonoscillatory treatment at jumps. Under-resolved shear-layer
simulations can also develop artificial vortices and oscillatory distortions along thin vorticity filaments. These
artifacts are associated with discretization errors and the distribution of numerical
dissipation~\cite{Brown1995,Minion1997,Drikakis2001}.

Selective central reconstruction of tangential velocity or shear characteristic components can suppress these
artifacts~\cite{Cham2025Central,Cham2026}. Related methods retain acoustic upwinding for robustness while reducing
dissipation selectively in non-acoustic fields~\cite{Cham2024LES}. A Ducros-type shock sensor may remain inactive at a
pure tangential-velocity jump with uniform pressure and zero velocity divergence. When this sensor controls centering,
central reconstruction may consequently be applied across the jump and generate oscillations~\cite{Cham2026}. Wave-MP
instead checks whether the central reconstruction satisfies an MP admissibility criterion. If it does not, MP limiting
suppresses oscillations but can broaden the transition~\cite{Cham2025Central}. These observations highlight the
importance of carefully controlling where shear-field centering is applied.

The proposed wavelet-based BVD framework addresses the loss of accuracy that can arise when TBV-based selection favors
less accurate reconstructions in smooth regions. The reconstruction is designed to meet the distinct requirements of
acoustic, contact, and shear waves and to improve the resolution of vortical structures in shear layers. The MR
criterion and the selective shear-centering rule operate without wave-family-specific physical sensors.

\begin{itemize}

\item \textbf{TBV limitations and independent MR-based accuracy preservation.} An interface-state error decomposition
shows that TBV measures jumps between reconstructed states while leaving the mean of the two reconstruction errors at
each interface unconstrained. Counterexamples combining THINC with either wavelet or polynomial reconstruction show that
smaller TBV can favor less accurate reconstructions in smooth regions. An independent MR criterion uses the magnitudes
and interlevel decay of detail coefficients to constrain BVD initiation and preserve the high-order reconstruction in
sufficiently resolved smooth regions.

\item \textbf{Characteristic-field-specific BVD reconstruction.} The same MR criterion is applied independently in each
characteristic field. Fourth-order average-interpolating wavelet upwind reconstruction serves as the common high-order
candidate. For the genuinely nonlinear acoustic fields, a single BVD stage uses WENO3-Z as the nonoscillatory
alternative. For the linearly degenerate contact and shear fields, the first and second BVD stages use mild and sharp
THINC candidates, respectively, to capture the corresponding discontinuities sharply.

\item \textbf{Selective shear-field centering guided by final BVD selection.} To better resolve vortical structures in
shear layers, the method centers the shear-field interface states only when both adjacent cells retain the wavelet
candidate after the final BVD selection. The final flags reflect the outcome of both BVD stages, including updates to
neighboring cells' flags in the first stage. If either adjacent cell selects THINC, the method retains both interface
states obtained after BVD selection, thereby preserving the selected nonlinear reconstruction near shear
discontinuities.

\end{itemize}

The numerical tests assess smooth-region accuracy preservation, discontinuity resolution, and vortical-structure
resolution. Smooth-flow tests compare the errors and convergence rates with those of the corresponding linear schemes.
Contact and shear transport tests examine sharp discontinuity capturing and the effect of selective centering.
Controlled shear-layer comparisons assess the acoustic candidate and shear centering, while shock-interaction tests
examine the performance of the complete scheme. A parameter study evaluates sensitivity to the MR settings over the
tested range.

The remainder of this paper is organized as follows. Section~\ref{sec:background} presents the finite-volume
formulation, reconstruction candidates, and conventional two-stage BVD procedure. Section~\ref{sec:Methods} analyzes the
accuracy limitation of TBV-based candidate selection and develops the accuracy-preserving, field-specific framework.
Section~\ref{sec:Numerical_results} assesses the numerical performance of the proposed scheme.
Section~\ref{sec:conclusions} presents the conclusions.

\section{Finite-volume formulation and reconstruction candidates}
\label{sec:background}
\subsection{Euler equations and characteristic fields}
\label{sec:euler_equations}

The two-dimensional Euler equations are written in conservative form as follows:
\begin{equation}
\begin{aligned}
&\mathbf{U}_t
+\mathbf{f}(\mathbf{U})_x
+\mathbf{g}(\mathbf{U})_y
= \mathbf{0},\\
&\mathbf{U}
= \left(
\rho,\,
\rho u,\,
\rho v,\,
E
\right)^{\mathrm T},\\
&\mathbf{f}(\mathbf{U})
= \left(
\rho u,\,
\rho u^2+p,\,
\rho uv,\,
u(E+p)
\right)^{\mathrm T},\\
&\mathbf{g}(\mathbf{U})
= \left(
\rho v,\,
\rho uv,\,
\rho v^2+p,\,
v(E+p)
\right)^{\mathrm T},
\end{aligned}
\label{eq:two-dimensional-euler}
\end{equation}
where $\rho$ denotes the density, $u$ and $v$ are the velocity components in the $x$- and $y$-directions, respectively,
$p$ is the pressure, and $E$ is the total energy per unit volume. For a calorically perfect gas,
\begin{equation}
E
=
\frac{p}{\gamma-1}
+\frac{1}{2}\rho\left(u^2+v^2\right),
\label{eq:total-energy}
\end{equation}
where $\gamma$ is the ratio of specific heats.

Reconstruction in local characteristic fields helps suppress oscillations near
discontinuities~\cite{Toro2013,Deng2019,Fu2016}. Let $\mathbf A_x=\partial\mathbf f/\partial\mathbf U$ and $\mathbf
A_y=\partial\mathbf g/\partial\mathbf U$ denote the flux Jacobians. The specific total enthalpy is $H=(E+p)/\rho$, and the
sound speed is $c=\sqrt{\gamma p/\rho}$. These quantities satisfy $c^2=(\gamma-1)(H-\mathbf V^2/2)$, where $\mathbf
V^2=u^2+v^2$.

For admissible states with $\rho>0$ and $p>0$, the two flux Jacobians admit the eigendecompositions
\begin{equation}
    \mathbf{A}_x
    =\mathbf{R}_x\boldsymbol{\Lambda}_x\mathbf{L}_x,
    \qquad
    \mathbf{A}_y
    =\mathbf{R}_y\boldsymbol{\Lambda}_y\mathbf{L}_y,
    \label{eq:Euler_eigendecomposition}
\end{equation}
where the columns of $\mathbf{R}_x$ and $\mathbf{R}_y$ are the right eigenvectors, and the rows of
$\mathbf{L}_x=\mathbf{R}_x^{-1}$ and $\mathbf{L}_y=\mathbf{R}_y^{-1}$ are the corresponding left eigenvectors. The
eigenvalue matrices are
\begin{equation}
    \boldsymbol{\Lambda}_x
    =\operatorname{diag}(u-c,\ u,\ u,\ u+c),
    \qquad
    \boldsymbol{\Lambda}_y
    =\operatorname{diag}(v-c,\ v,\ v,\ v+c).
    \label{eq:Euler_characteristic_speeds}
\end{equation}

We use the following right and left eigenvector matrices~\cite{Toro2013}. Their scaling also specifies the convention
for the MR magnitude threshold introduced below. In the $x$-direction,
\begin{equation}
\begin{aligned}
    \mathbf{R}_x &=
    \begin{pmatrix}
        1 & 1 & 0 & 1\\
        u-c & u & 0 & u+c\\
        v & v & 1 & v\\
        H-uc & \dfrac{\mathbf{V}^2}{2} & v & H+uc
    \end{pmatrix},
    \\[8pt]
    \mathbf{L}_x &=
    \frac{1}{2c^2}
    \begin{pmatrix}
        \dfrac{\gamma-1}{2}\mathbf{V}^2+uc
        & -(\gamma-1)u-c & -(\gamma-1)v & \gamma-1\\[4pt]
        2c^2-(\gamma-1)\mathbf{V}^2
        & 2(\gamma-1)u & 2(\gamma-1)v & -2(\gamma-1)\\[2pt]
        -2vc^2 & 0 & 2c^2 & 0\\[2pt]
        \dfrac{\gamma-1}{2}\mathbf{V}^2-uc
        & -(\gamma-1)u+c & -(\gamma-1)v & \gamma-1
    \end{pmatrix}.
\end{aligned}
\label{eq:eigenmatrices_x}
\end{equation}
In the $y$-direction,
\begin{equation}
\begin{aligned}
    \mathbf{R}_y &=
    \begin{pmatrix}
        1 & 0 & 1 & 1\\
        u & 1 & u & u\\
        v-c & 0 & v & v+c\\
        H-vc & u & \dfrac{\mathbf{V}^2}{2} & H+vc
    \end{pmatrix},
    \\[8pt]
    \mathbf{L}_y &=
    \frac{1}{2c^2}
    \begin{pmatrix}
        \dfrac{\gamma-1}{2}\mathbf{V}^2+vc
        & -(\gamma-1)u & -(\gamma-1)v-c & \gamma-1\\[4pt]
        -2uc^2 & 2c^2 & 0 & 0\\[2pt]
        2c^2-(\gamma-1)\mathbf{V}^2
        & 2(\gamma-1)u & 2(\gamma-1)v & -2(\gamma-1)\\[2pt]
        \dfrac{\gamma-1}{2}\mathbf{V}^2-vc
        & -(\gamma-1)u & -(\gamma-1)v+c & \gamma-1
    \end{pmatrix}.
\end{aligned}
\label{eq:eigenmatrices_y}
\end{equation}

Using a locally fixed characteristic basis evaluated at a reference state, we define the characteristic projections as
\begin{equation}
    \mathbf{w}^{(x)}=\mathbf{L}_x\mathbf{U},
    \qquad
    \mathbf{w}^{(y)}=\mathbf{L}_y\mathbf{U}.
    \label{eq:local_characteristic_variables}
\end{equation}

The physical interpretation of the projected fields follows from considering infinitesimal perturbations about a fixed
reference state:
\begin{equation}
    \delta\mathbf{w}^{(x)}
    =\mathbf{L}_x\delta\mathbf{U}
    =
    \left(
        \frac{\delta p-\rho c\,\delta u}{2c^2},
        \ \delta\rho-\frac{\delta p}{c^2},
        \ \rho\,\delta v,
        \ \frac{\delta p+\rho c\,\delta u}{2c^2}
    \right)^{\mathrm T},
    \label{eq:characteristic_amplitudes_x}
\end{equation}
and
\begin{equation}
    \delta\mathbf{w}^{(y)}
    =\mathbf{L}_y\delta\mathbf{U}
    =
    \left(
        \frac{\delta p-\rho c\,\delta v}{2c^2},
        \ \rho\,\delta u,
        \ \delta\rho-\frac{\delta p}{c^2},
        \ \frac{\delta p+\rho c\,\delta v}{2c^2}
    \right)^{\mathrm T}.
    \label{eq:characteristic_amplitudes_y}
\end{equation}
All coefficients are evaluated at the reference state. Thus, the acoustic fields correspond to components 1 and 4 in
both directions. The contact and shear fields correspond to components 2 and 3, respectively, in the $x$-direction and
to components 3 and 2, respectively, in the $y$-direction.

\paragraph{Acoustic fields.}
The amplitudes couple pressure and normal-velocity perturbations through $(\delta p\mp\rho c\,\delta u)/(2c^2)$ in the
$x$-direction and $(\delta p\mp\rho c\,\delta v)/(2c^2)$ in the $y$-direction. The corresponding characteristic speeds
are $u\mp c$ and $v\mp c$. These fields are genuinely nonlinear: compressive disturbances may steepen into shocks, while
expansive waves spread into rarefactions. Their reconstruction must therefore resolve smooth acoustic variations and
remain nonoscillatory as steep fronts develop.

\paragraph{Contact field.}
The contact amplitude is $\delta\rho-\delta p/c^2$, and the field propagates at the normal fluid velocity. It is
linearly degenerate and transports density and entropy variations. Across a pure contact discontinuity, pressure and
both velocity components are continuous, while density and entropy are discontinuous. A contact jump has no nonlinear
self-steepening mechanism to offset numerical smearing. Its reconstruction must therefore maintain a sharp density
transition while also preserving accuracy for smooth entropy variations.

\paragraph{Shear field.}
The shear amplitudes are $\rho\,\delta v$ for an $x$-normal interface and $\rho\,\delta u$ for a $y$-normal interface.
They describe tangential-velocity perturbations advected at the normal fluid velocity. A pure shear jump can occur with
continuous density, pressure, and normal velocity. The same linearly degenerate field also supports smooth shear
profiles. Its numerical treatment must therefore limit dissipation in smooth regions and preserve a sharp,
nonoscillatory representation of tangential-velocity jumps. These distinct field properties guide the candidate choices
and centering rule in Section~\ref{subsubsec:Characteristics-specificBVD}.

\subsection{Finite-volume formulation}
\label{subsec:FVM}

To introduce the finite-volume formulation, consider the one-dimensional scalar conservation law
\begin{equation}
    \frac{\partial u}{\partial t}
    +\frac{\partial f(u)}{\partial x}=0.
    \label{eq:scalar_conservation_law}
\end{equation}
Here $f(u)$ is the physical flux. The computational domain is partitioned into uniform cells
$\mathcal I_l=[x_{l-1/2},x_{l+1/2}]$ of width $\Delta x$. The cell average is
\begin{equation}
    \bar u_l(t)=\frac{1}{\Delta x}
    \int_{x_{l-1/2}}^{x_{l+1/2}}u(x,t)\,\mathrm{d}x.
    \label{eq:uaverage}
\end{equation}
Integrating Eq.~\eqref{eq:scalar_conservation_law} over $\mathcal I_l$ and replacing the interface fluxes by numerical
fluxes gives the semidiscrete update

\begin{equation}
    \frac{\mathrm{d}\bar{u}_l}{\mathrm{d}t}
    =
    -\frac{1}{\Delta x}
    \left(
        \widehat{f}_{l+1/2}
        -\widehat{f}_{l-1/2}
    \right).
    \label{eq:ODEs}
\end{equation}
The numerical flux at $x_{l+1/2}$ is evaluated using an approximate Riemann solver:
\begin{equation}
    \widehat{f}_{l+1/2}
    =
    \mathcal{F}^{\mathrm{Riemann}}
    \left(
        u_{l+1/2}^{L},
        u_{l+1/2}^{R}
    \right),
    \label{eq:RiemannSolver}
\end{equation}
where $u_{l+1/2}^{L}$ and $u_{l+1/2}^{R}$ are the left and right interface states reconstructed from neighboring cell
averages. A representative scalar numerical flux has the central--dissipative form
\begin{equation}
\begin{aligned}
    \mathcal{F}^{\mathrm{Riemann}}
    \left(u_{l+1/2}^{L},u_{l+1/2}^{R}\right)
    &=
    \frac{1}{2}
    \left[
        f\!\left(u_{l+1/2}^{L}\right)
        +f\!\left(u_{l+1/2}^{R}\right)
    \right]
    -\frac{|a_{l+1/2}|}{2}
    \left(u_{l+1/2}^{R}-u_{l+1/2}^{L}\right),
\end{aligned}
\label{eq:RiemannFluxCanonical}
\end{equation}
where $a_{l+1/2}$ denotes the characteristic wave speed at the interface.

For the two-dimensional Euler equations on a Cartesian grid, the corresponding update is
\begin{equation}
\frac{\mathrm d\overline{\mathbf U}_{i,j}}{\mathrm dt}
=-\frac{\widehat{\mathbf f}_{i+1/2,j}-\widehat{\mathbf f}_{i-1/2,j}}{\Delta x}
 -\frac{\widehat{\mathbf g}_{i,j+1/2}-\widehat{\mathbf g}_{i,j-1/2}}{\Delta y}.
\label{eq:Euler_FV_update}
\end{equation}
Here $\overline{\mathbf U}_{i,j}$ is the conservative cell-average vector, and the face-averaged numerical fluxes are
approximated by one flux evaluation at each face midpoint. Reconstruction is performed dimension by dimension.
The semidiscrete systems are advanced using strong stability-preserving (SSP) Runge--Kutta
methods~\cite{Gottlieb2001}.

\subsection{Wavelet representation and linear candidate}
\label{subsec:multiresolution_analysis}

Average-interpolating wavelets represent a function through its cell averages, making the representation compatible with
the conservative finite-volume unknowns~\cite{Harten1995CPAM,Yang2026}. Let
$\phi_{j,k}(x)=\phi(2^jx-k)$ denote the translated and dilated scaling functions. The average-interpolating condition
and the corresponding approximation are
\begin{equation}
\int_k^{k+1}\phi(x)\,\mathrm{d}x=\delta_{k,0},
\qquad
\mathcal P_j f(x)=\sum_k\bar f_{j,k}\phi_{j,k}(x),
\label{eq:AIW_average_representation}
\end{equation}
where $\bar f_{j,k}$ is the average over the level-$j$ cell and $\delta_{k,0}$ is the Kronecker delta. In this
representation, the cell averages are the scaling coefficients, and $\mathcal P_j$ is the approximation operator. An
$N$th-order construction reproduces polynomials through degree $N-1$:
\begin{equation}
\mathcal P_j x^p=x^p,\qquad p=0,\ldots,N-1.
\label{eq:AIW_polynomial_reproduction}
\end{equation}
For a bounded interval $\Omega$, let $h_j=2^{-j}$ denote the cell width at resolution level $j$. Assume a sufficiently
smooth extension to $\widetilde\Omega$ containing the required scaling-function supports. Under the usual locality and uniform
stability assumptions, polynomial reproduction gives
\begin{equation}
\|f-\mathcal P_j f\|_{L^\infty(\Omega)}
\le C h_j^q |f|_{C^q(\widetilde\Omega)},
\qquad q=\min\{N,r\},\quad f\in C^r(\widetilde\Omega),
\label{eq:AIW_local_approximation_bound}
\end{equation}
with $C$ independent of the resolution level~\cite{Daubechies1992}. The cell averages outside $\Omega$ that enter the
reconstruction must be supplied with the same regularity and accuracy as the interior data. This estimate describes the
linear wavelet approximation.

The asymmetric and symmetric wavelet constructions have distinct roles in the proposed method. Asymmetric wavelets
define the upwind interface reconstruction. Wavelet coefficients associated with the symmetric construction are used to
assess local regularity without introducing a preferred upwind direction into the detection criterion.

The approximation spaces form a nested hierarchy, with $V_{j+1}=V_j\oplus W_j$, where the direct sum need not be
orthogonal. For this average-interpolating construction, the scaling and wavelet functions satisfy~\cite{Yang2026}
\begin{equation}
\phi(x)=\sum_k\zeta_k\phi(2x-k),
\qquad
\psi(x)=\phi(2x)-\phi(2x-1).
\label{eq:refinew}
\end{equation}
Here $\zeta_k$ are the filter coefficients of the scaling function, and the wavelet functions
$\psi_{j,m}(x)=\psi(2^jx-m)$ span the detail space $W_j$. The two-level decomposition is
\begin{equation}
\mathcal P_{j+1}f(x)=\mathcal P_j f(x)+\sum_m d_{j,m}\psi_{j,m}(x).
\label{eq:pj1}
\end{equation}
Conservative restriction between successive levels gives
\begin{equation}
\bar f_{j,k}=\frac12\left(\bar f_{j+1,2k}+\bar f_{j+1,2k+1}\right).
\label{eq:scalingcoeff}
\end{equation}

The associated conservative prediction operator maps coarse-level cell averages to predicted fine-level averages
while preserving each parent-cell average. The wavelet coefficients are computed as
\begin{equation}
    d_{j,m}
    =
    \bar{f}_{j+1,2m}
    -\sum_n \zeta_{2n}\bar{f}_{j,m-n}.
    \label{eq:djm}
\end{equation}
In this linear average-interpolating representation, each wavelet coefficient $d_{j,m}$ is the difference between
a fine-level cell average and its coarse-level prediction. We refer to these quantities as detail coefficients
in the multiresolution algorithm. Recursively applying Eq.~\eqref{eq:pj1} gives the equivalent multiresolution
representation of the finest-level approximation:
\begin{equation}
\mathcal P_J f(x)
=\sum_{k\in\mathcal K_{j_0}}\bar f_{j_0,k}\phi_{j_0,k}(x)
+\sum_{j=j_0}^{J-1}\sum_{m\in\Lambda_j}d_{j,m}\psi_{j,m}(x).
\label{eq:mapprox}
\end{equation}
Here $j_0$ and $J$ denote the coarsest and finest levels. On $\Omega$, the index sets $\mathcal K_{j_0}$ and $\Lambda_j$
contain the scaling and wavelet functions whose supports intersect the domain. The extension to $\widetilde\Omega$
supplies any required exterior cell averages. Equation~\eqref{eq:mapprox} is equivalent to the single-level expansion at
level $J$: it expresses the same approximation as a coarse-scale approximation plus the wavelet contributions at
successive levels. The magnitudes of the detail coefficients and their interlevel decay provide the regularity information used
below. The present MR criterion requires only two auxiliary coarse levels; the governing equations are evolved
on the original uniform grid.

The symmetric construction used for the MR criterion is specified in
Section~\ref{subsubsec:MRAccuracy_preservation}. The reflected asymmetric constructions with
$N=4$ and shift parameter $b=\pm1$ give the fourth-order average-interpolating wavelet upwind reconstruction, denoted by
AIWU4~\cite{Yang2026}:
\label{subsubsec:Wavelet_upwind_reconstruction}
\begin{equation}
\begin{aligned}
&u_{l+1/2}^{L}
 = \sum_{r=-3}^{2} a_r\bar{u}_{l+r},
 \qquad
 u_{l+1/2}^{R}
 = \sum_{r=-3}^{2} a_r\bar{u}_{l+1-r},\\
&(a_{-3},a_{-2},a_{-1},a_0,a_1,a_2)
 = \frac{1}{1548}(3,67,-427,1365,590,-50).
\end{aligned}
\label{eq:AIWU4_coefficients}
\end{equation}
The two stencils are mirror images about the interface.

\subsection{THINC candidates}
\label{subsubsec:THINC_reconstruction}

The THINC reconstruction employs a monotone hyperbolic tangent profile to represent sharp transitions, providing a
compact nonlinear candidate for discontinuity capturing~\cite{Deng2019,Sun2016}. Within cell $\mathcal{I}_l$, the
reconstruction is given by
\begin{equation}
    \tilde{u}_l^{T}(x)
    =
    \bar{u}_{\min}
    +
    \frac{\bar{u}_{\max}}{2}
    \left[
        1+\theta\tanh\left(
            \beta\left(
                \frac{x-x_{l-1/2}}{\Delta x}-\tilde{x}_l
            \right)
        \right)
    \right],
    \label{eq:THINCF}
\end{equation}
where $\bar{u}_{\min}=\min\{\bar{u}_{l-1},\bar{u}_{l+1}\}$,
$\bar{u}_{\max}=\max\{\bar{u}_{l-1},\bar{u}_{l+1}\}-\bar{u}_{\min}$, and
$\theta=\operatorname{sgn}(\bar{u}_{l+1}-\bar{u}_{l-1})$. The parameter $\beta>0$ controls the transition thickness:
smaller values produce more gradual transitions, whereas larger values yield steeper profiles. The dimensionless
jump-center parameter $\tilde{x}_l$ is determined by the cell-average constraint
\begin{equation}
    \bar{u}_l
    =
    \frac{1}{\Delta x}
    \int_{x_{l-1/2}}^{x_{l+1/2}}
    \tilde{u}_l^{T}(x)\,\mathrm{d}x.
    \label{eq:jumpcenter}
\end{equation}

THINC reconstruction is applied when the neighboring cell averages are strictly monotone, i.e.,
$(\bar{u}_{l+1}-\bar{u}_l)(\bar{u}_l-\bar{u}_{l-1})>0$. Otherwise, a piecewise-constant reconstruction is used. The
resulting reconstructions for interface values are given by~\cite{Deng2019}
\begin{align}
    &u_{l+1/2}^{L,T}
    =
    \begin{cases}
        \displaystyle
        \bar{u}_{\min}
        +\frac{\bar{u}_{\max}}{2}
        \left(
            1+\theta\frac{\tanh(\beta)+A}{1+A\tanh(\beta)}
        \right),
        & (\bar{u}_{l+1}-\bar{u}_l)(\bar{u}_l-\bar{u}_{l-1})>0,\\[1ex]
        \bar{u}_l,
        & \text{otherwise},
    \end{cases}
    \label{eq:LeftTHINC}
    \\[2ex]
    &u_{l-1/2}^{R,T}
    =
    \begin{cases}
        \displaystyle
        \bar{u}_{\min}
        +\frac{\bar{u}_{\max}}{2}(1+\theta A),
        & (\bar{u}_{l+1}-\bar{u}_l)(\bar{u}_l-\bar{u}_{l-1})>0,\\[1ex]
        \bar{u}_l,
        & \text{otherwise},
    \end{cases}
    \label{eq:RightTHINC}
\end{align}
where
\begin{equation}
    A=\frac{B/\cosh(\beta)-1}{\tanh(\beta)},
    \qquad
    B=\exp\left[\theta\beta(2C-1)\right],
    \qquad
    C=\frac{\bar{u}_l-\bar{u}_{\min}+\epsilon}
           {\bar{u}_{\max}+\epsilon}.
    \label{eq:THINC_auxiliary_parameters}
\end{equation}
Here, $\epsilon=10^{-20}$ is a small parameter to avoid division by zero.

The choice of $\beta$ affects both reconstruction accuracy and discontinuity resolution. He et al.~\cite{He2022BVD}
showed that the THINC with $\beta=\ln 3$ belongs to the family of TVD schemes and achieves second-order accuracy in
smooth monotone regions. Larger values introduce a stronger compressive effect and produce a sharper representation of
discontinuities~\cite{Deng2020}. We therefore employ two THINC candidates, with $\beta_s=\ln 3$ and $\beta_h=1.6$, to
provide mild and sharp profiles, respectively. Their interface states are denoted by $u_{l+1/2}^{L,Ts}$ and
$u_{l-1/2}^{R,Ts}$ for $\beta_s$, and by $u_{l+1/2}^{L,Th}$ and $u_{l-1/2}^{R,Th}$ for $\beta_h$.

\subsection{Conventional two-stage BVD selection}
\label{subsubsec:wavelet-THINC_BVD_reconstruction}

The dissipative term in Eq.~\eqref{eq:RiemannFluxCanonical} motivates reducing reconstructed-state jumps. The
conventional $\mathrm{AIW_4T_2\text{-}BVD}$ scheme combines the fourth-order AIWU4 candidate with the two THINC profiles
through the two-stage procedure of Deng et al.~\cite{Deng2019}. We denote the wavelet, mild THINC, and sharp THINC
candidates by $W$, $Ts$, and $Th$, respectively. Their states are computed using Eq.~\eqref{eq:AIWU4_coefficients} and
Eqs.~\eqref{eq:LeftTHINC}--\eqref{eq:THINC_auxiliary_parameters}. For $q\in\{W,Ts,Th\}$, the total boundary variation
associated with cell $\mathcal I_l$ is
\begin{equation}
\mathrm{TBV}_l^q=
|u_{l+1/2}^{L,q}-u_{l+1/2}^{R,q}|+
|u_{l-1/2}^{L,q}-u_{l-1/2}^{R,q}|.
\label{eq:TBV}
\end{equation}
At $x_{l+1/2}$, the left state is supplied by cell $\mathcal I_l$ and the right state by cell $\mathcal I_{l+1}$. To
evaluate $\mathrm{TBV}_l^q$, the same candidate family $q$ is used for all states contributing to the two boundary
jumps. This candidate TBV is distinguished below from the TBV of a mixed reconstruction, in which adjacent cells may
retain different candidates.

\noindent\textbf{Stage 1: Wavelet--mild THINC selection.}
Initialize the BVD selection flags to $\mathrm{flag}(l)=0$ throughout the domain. Wherever mild THINC reduces
the candidate TBV, update the flags of the target cell and its immediate neighbors:
\begin{equation}
\mathrm{flag}(l+i)\leftarrow1,\qquad i=-1,0,1,
\qquad\text{if }\mathrm{TBV}_l^{Ts}<\mathrm{TBV}_l^W.
\label{eq:MarkcellTs}
\end{equation}
All first-stage comparisons use the candidate states computed before selection. Complete all first-stage flag
updates before changing any interface states. The first-stage states supplied by cell $\mathcal I_l$ are then
\begin{equation}
\left(u_{l+1/2}^{L,(1)},u_{l-1/2}^{R,(1)}\right)=
\begin{cases}
\left(u_{l+1/2}^{L,Ts},u_{l-1/2}^{R,Ts}\right),&\mathrm{flag}(l)=1,\\
\left(u_{l+1/2}^{L,W},u_{l-1/2}^{R,W}\right),&\text{otherwise}.
\end{cases}
\label{eq:conventional_stage1_states}
\end{equation}
An update initiated in an adjacent cell can therefore set a cell's flag to select mild THINC even when its own
TBV comparison does not favor this candidate.

\noindent\textbf{Stage 2: Selection of sharp THINC.}
Evaluate the TBV of the mixed first-stage reconstruction:
\begin{equation}
\mathrm{TBV}_l^{(1)}=
|u_{l+1/2}^{L,(1)}-u_{l+1/2}^{R,(1)}|
+|u_{l-1/2}^{L,(1)}-u_{l-1/2}^{R,(1)}|.
\label{eq:TBVSelect1}
\end{equation}
Each state in this expression is supplied by the reconstruction retained in its adjacent cell after Stage 1. The two
sides of an interface may therefore come from different candidate families. Compute $\mathrm{TBV}_l^{Th}$ from the sharp
THINC states using Eq.~\eqref{eq:TBV}. Select sharp THINC only in the target cell when its TBV is smaller than that of
the mixed first-stage reconstruction:
\begin{equation}
\mathrm{flag}(l)\leftarrow2,
\qquad\text{if }\mathrm{TBV}_l^{Th}<\mathrm{TBV}_l^{(1)}.
\label{eq:MarkcellTh}
\end{equation}
Evaluate both TBVs before applying any second-stage updates. After all second-stage decisions have been made, assign the
final states supplied by each cell as
\begin{equation}
\left(u_{l+1/2}^{L},u_{l-1/2}^{R}\right)=
\begin{cases}
\left(u_{l+1/2}^{L,Th},u_{l-1/2}^{R,Th}\right),&\mathrm{flag}(l)=2,\\
\left(u_{l+1/2}^{L,(1)},u_{l-1/2}^{R,(1)}\right),&\text{otherwise}.
\end{cases}
\label{eq:conventional_stage2_states}
\end{equation}
Thus, flags 0, 1, and 2 identify wavelet, mild THINC, and sharp THINC, respectively. A comparison updates the flags of
neighboring cells only in Stage 1. For the Euler equations, candidate reconstruction and selection are performed
independently in each local characteristic field using a Roe-averaged interface basis~\cite{Roe1997,Toro2013}.

\section{Unified wavelet BVD framework with characteristic-field-specific reconstruction}
\label{sec:Methods}
The framework coordinates accuracy preservation, candidate selection, and shear-field centering through MR masks and BVD
selection flags. The MR masks determine where BVD comparisons may initiate nonlinear selection. The final BVD selection
flags in the shear field determine whether centering is applied. These operations are performed in the following order:
\begin{enumerate}[(1)]
\item Assess each characteristic field independently using a common MR criterion based on the magnitudes and interlevel
decay of detail coefficients. The resulting masks constrain where BVD comparisons may initiate nonlinear selection.
\item Perform BVD selection with candidates appropriate to each field. The acoustic alternative provides
nonoscillatory shock capturing, while mild and sharp THINC candidates provide compact profiles for contact and shear
discontinuities.
\item Apply selective shear-field centering only at interfaces where both adjacent cells retain the wavelet candidate
after final BVD selection. Retain the selected nonlinear states at all other shear interfaces.
\end{enumerate}
The framework is unified by the common regularity assessment and the consistent use of selection flags across the
characteristic fields. The alternative candidates and numbers of BVD stages can differ between fields. The wavelet
orders and threshold parameters specify the implementation studied here. We first examine the accuracy limitation of TBV-based selection, then present the
MR masks and the field-specific reconstruction procedure.

\subsection{Accuracy limitation of TBV selection}
\label{subsubsec:BVD_counterexample}

At a smooth interface, the jump between the left and right reconstructed states enters both TBV and the
dissipative contribution to the numerical flux. This jump does not directly measure either state's error relative
to the exact interface value. The analysis below separates these errors and shows how they enter the numerical flux.

The mechanism can be examined through a decomposition of the interface-state errors. For a scalar quantity $q$, let
$q^\ast=q(x_{l+1/2})$ denote the exact value at a smooth interface. Define
\begin{equation}
\begin{aligned}
\varepsilon^L
&=q_{l+1/2}^L-q^\ast,
&\qquad
\varepsilon^R
&=q_{l+1/2}^R-q^\ast,\\
\mu_{l+1/2}
&=\frac{\varepsilon^L+\varepsilon^R}{2},
&\qquad
\delta_{l+1/2}
&=q_{l+1/2}^R-q_{l+1/2}^L
 =\varepsilon^R-\varepsilon^L.
\end{aligned}
\label{eq:BVD_interface_error_definitions}
\end{equation}
These definitions yield
\begin{equation}
\frac{(\varepsilon^L)^2+(\varepsilon^R)^2}{2}
=
\mu_{l+1/2}^{\,2}
+\frac{\delta_{l+1/2}^{\,2}}{4}.
\label{eq:BVD_error_decomposition}
\end{equation}
Equation~\eqref{eq:BVD_error_decomposition} separates two contributions to the interface-state errors. The quantity
$\mu$ is their mean error relative to $q^\ast$, while $\delta$ measures the difference between the two reconstructed
states. TBV measures the jumps at the two boundaries of a cell but does not directly measure the corresponding mean
errors. Two states can consequently be close to each other while both differ substantially from the exact value.
For an accurate reconstruction, both the mean error and the jump are small; a small jump alone is insufficient to
identify that reconstruction. Since $q^\ast$ is generally unavailable during computation, $\mu$ cannot be evaluated
directly for candidate selection. The decomposition instead provides an error diagnostic when an exact or sufficiently
accurate reference solution is available.

The mean error also affects the central contribution to the numerical flux. Omitting the interface subscripts, consider
a scalar numerical flux with a frozen dissipation coefficient $\nu\ge0$: $\widehat f=[f(q^L)+f(q^R)]/2-\nu\delta/2$. If
$f$ is three times continuously differentiable near $q^\ast$, Taylor expansion gives
\begin{equation}
\widehat f-f(q^\ast)
=
f'(q^\ast)\mu-\frac{\nu}{2}\delta
+\frac{f''(q^\ast)}{2}
\left(\mu^2+\frac{\delta^2}{4}\right)
+\mathcal O\bigl((|\mu|+|\delta|)^3\bigr).
\label{eq:BVD_flux_error}
\end{equation}
The expansion contains a first-order term $f'(q^\ast)\mu$ that depends on the mean error. Reducing $|\delta|$ alone does
not ensure that this term becomes smaller. For positive linear advection, $f(q)=aq$ and $\nu=a>0$, the relation is exact:
$\widehat f-f(q^\ast)=a(\mu-\delta/2)$. Equation~\eqref{eq:BVD_flux_error} describes a scalar flux with a frozen
dissipation coefficient; it is not an exact expansion of every nonlinear approximate Riemann solver. The separation
between mean error and state disagreement also remains relevant when a system is locally linearized.

For two reconstruction candidates $Q_1$ and $Q_2$, define the interface-state error measure $\mathcal
E_{Q_k}^2=\sum_{b=l\pm1/2}(\mu_{Q_k,b}^2+\delta_{Q_k,b}^2/4)$, $k=1,2$. A TBV comparison favors $Q_2$ despite $\mathcal
E_{Q_2}>\mathcal E_{Q_1}$ when
\begin{equation}
\begin{aligned}
\mathrm{TBV}_l^{Q_2}&<\mathrm{TBV}_l^{Q_1},\\
\sum_{b=l\pm1/2}
\left(\mu_{Q_2,b}^2-\mu_{Q_1,b}^2\right)
&>
\frac14\sum_{b=l\pm1/2}
\left(\delta_{Q_1,b}^2-\delta_{Q_2,b}^2\right).
\end{aligned}
\label{eq:BVD_misselection_condition}
\end{equation}
The first inequality means that TBV favors $Q_2$. The second means that the increase in the squared mean-error
contribution exceeds the net reduction in the squared-jump contribution, so $Q_2$ has the larger interface-state error
measure. In a two-stage BVD
procedure, these comparisons must be distinguished from the final reconstruction. A first-stage comparison initiated in an adjacent cell can
update a cell's BVD selection flag even when its own comparison favors the wavelet candidate. Simultaneous updates also change the states
supplied by adjacent cells. The final mixed reconstruction therefore need not minimize the TBV of every cell.

\begin{figure}[pos=!htbp,abovecap=3pt,belowcap=2pt]
\centering
\begin{minipage}[t]{0.32\textwidth}
\centering
\includegraphics[width=\linewidth]{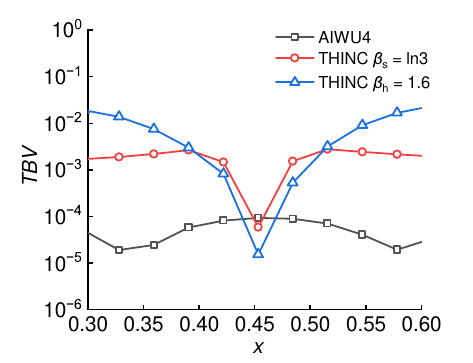}\par
{\footnotesize\textbf{(a)}}
\end{minipage}\hfill
\begin{minipage}[t]{0.32\textwidth}
\centering
\includegraphics[width=\linewidth]{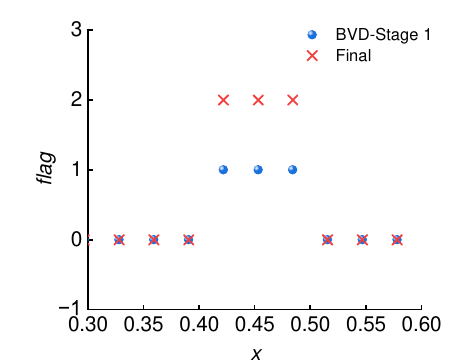}\par
{\footnotesize\textbf{(b)}}
\end{minipage}\hfill
\begin{minipage}[t]{0.32\textwidth}
\centering
\includegraphics[width=\linewidth]{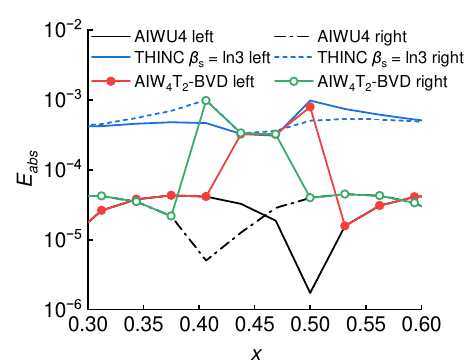}\par
{\footnotesize\textbf{(c)}}
\end{minipage}

\vspace{0.3em}

\begin{minipage}[t]{0.32\textwidth}
\centering
\includegraphics[width=\linewidth]{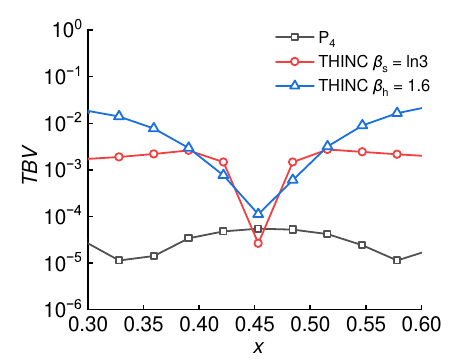}\par
{\footnotesize\textbf{(d)}}
\end{minipage}\hfill
\begin{minipage}[t]{0.32\textwidth}
\centering
\includegraphics[width=\linewidth]{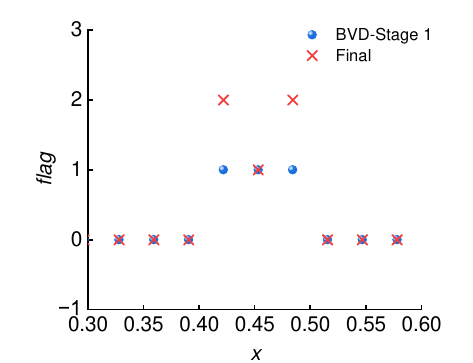}\par
{\footnotesize\textbf{(e)}}
\end{minipage}\hfill
\begin{minipage}[t]{0.32\textwidth}
\centering
\includegraphics[width=\linewidth]{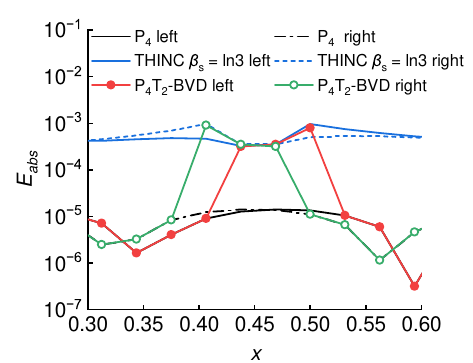}\par
{\footnotesize\textbf{(f)}}
\end{minipage}

\caption{Counterexamples to TBV-based candidate selection in smooth regions for the $\mathrm{AIW_4T_2\text{-}BVD}$ (upper
row) and $\mathrm{P_4T_2\text{-}BVD}$ (lower row) reconstructions. (a) and (d): TBVs of the high-order, mild
THINC, and sharp THINC candidates. (b) and (e): first-stage and final selection flags, where $0$, $1$, and $2$ denote
the high-order, mild THINC ($\beta_s=\ln 3$), and sharp THINC ($\beta_h=1.6$) reconstructions, respectively. (c) and
(f): absolute errors of the left and right interface states obtained with the high-order candidate, the mild THINC
candidate, and the final reconstruction.}
\label{fig:BVDsmoothCounterexamples}
\end{figure}

We construct separate counterexamples for the wavelet-based $\mathrm{AIW_4T_2\text{-}BVD}$ reconstruction described
above and the polynomial-based $\mathrm{P_4T_2\text{-}BVD}$ reconstruction of Deng et al.~\cite{Deng2019}. Both examples
use exact cell averages on the periodic interval $[0,1]$ with $N_x=32$ uniform cells. For these examples, cells are
numbered from one, with $\mathcal I_l=[(l-1)\Delta x,l\Delta x]$. The smooth periodic functions for the wavelet- and
polynomial-based reconstructions are, respectively,
\begin{align}
q_{\mathrm W}(x)
&=
1+0.2\sin(2\pi x+0.070)
-0.1\sin(4\pi x-2.650),
\label{eq:wavelet_BVD_counterexample}\\
q_{\mathrm P}(x)
&=
1+0.2\sin(2\pi x+0.070)
-0.1\sin(4\pi x-2.655).
\label{eq:polynomial_BVD_counterexample}
\end{align}
Figure~\ref{fig:BVDsmoothCounterexamples} compares the candidate TBVs, the first-stage and final candidate-selection
flags, and the absolute interface-state errors. The upper and lower rows show the wavelet- and polynomial-based
results, respectively.

For the wavelet-based example, the cell averages $\bar q_{14}$, $\bar q_{15}$, and $\bar q_{16}$ decrease strictly,
although the exact function increases within $\mathcal I_{15}$. For this cell, the first-stage TBVs are
$9.2835\times10^{-5}$ for the fourth-order wavelet candidate and $5.8720\times10^{-5}$ for the mild THINC candidate with
$\beta_s=\ln 3$. The smaller THINC TBV triggers first-stage updates of the selection flags in $\mathcal I_{14}$--$\mathcal I_{16}$. The second
stage then selects the sharp THINC candidate with $\beta_h=1.6$ in these cells, as shown in
Fig.~\ref{fig:BVDsmoothCounterexamples}(a) and (b). The final reconstruction produces larger absolute interface-state
errors near $\mathcal I_{15}$ than the wavelet candidate, as shown in Fig.~\ref{fig:BVDsmoothCounterexamples}(c). The
root-mean-square error of the four reconstructed states at the two boundaries of $\mathcal I_{15}$ increases from
$2.4525\times10^{-5}$ for the wavelet candidate to $3.2714\times10^{-4}$ for the final reconstruction. The interface
jumps nevertheless remain small, indicating a substantial mean-error contribution that is not measured by TBV.

The polynomial example likewise selects THINC in the smooth region while increasing interface-state errors relative to
the high-order candidate; see Fig.~\ref{fig:BVDsmoothCounterexamples}(d), (e), and (f). The limitation therefore occurs
among the actual candidates of both two-stage reconstructions.

\paragraph{Implication for accuracy preservation.}
These examples expose a mismatch between the monotonicity of cell averages and the variation within a cell. On a uniform
grid, expansion about the cell center gives
\begin{equation}
\begin{aligned}
\frac{\bar q_{l+1}-\bar q_l}{\Delta x}
&=
q'(x_l)+\frac{\Delta x}{2}q''(x_l)
+\frac{5\Delta x^2}{24}q'''(x_l)
+\mathcal O(\Delta x^3),\\
\frac{\bar q_l-\bar q_{l-1}}{\Delta x}
&=
q'(x_l)-\frac{\Delta x}{2}q''(x_l)
+\frac{5\Delta x^2}{24}q'''(x_l)
+\mathcal O(\Delta x^3).
\end{aligned}
\label{eq:cell_average_slope_expansion}
\end{equation}
When $q'(x_l)$ is small, the higher-derivative terms can determine the signs of the two discrete slopes. This can also
occur when smooth modes nearly cancel in the local slope. The neighboring cell averages may then satisfy the
monotonicity condition for THINC even though a monotone THINC profile poorly represents the exact variation within the
cell. Reconstructions in adjacent cells can share this error while producing small interface jumps. On a fixed grid,
assume that the two sides of each comparison used in reconstruction and BVD selection differ by a nonzero amount.
Sufficiently small smooth perturbations of the input function then preserve the comparison results and leave the
selected candidate unchanged. Its interface-state error also remains larger than that of the high-order reconstruction,
so the same misselection occurs for a family of nearby smooth functions.

The semidiscrete update depends on the difference of the flux errors across a cell, $-(e^f_{l+1/2}-e^f_{l-1/2})/\Delta
x$, where $e_b^f=\widehat f_b-f(q_b^\ast)$. A spatially constant flux error cancels in this difference. A spatially
varying flux error changes the cell averages, which are then used in the next reconstruction and TBV comparison.
Inaccurate selection can thus affect subsequent selection decisions and accumulate solution error during evolution. The
interface analysis identifies this mechanism but does not determine a global convergence rate. The simple-wave and
isentropic-vortex tests below examine its effect on solution accuracy. These observations motivate supplementing TBV
with an independent regularity assessment to protect sufficiently resolved smooth regions.

\subsection{Independent multiresolution-based accuracy preservation}
\label{subsubsec:MRAccuracy_preservation}

The detail coefficients in the multiresolution representation in Eq.~\eqref{eq:mapprox} measure errors in conservative
prediction between successive resolutions and provide information about local regularity. Following the classical
cell-average MR analysis~\cite{Harten1995CPAM,Harten1997}, consider a piecewise-smooth function $f$ whose lowest-order
discontinuous derivative at $x=\bar{x}$ is $f^{(p)}$, where $p=0$ denotes a jump in the function itself. Assuming
sufficient smoothness on either side of $\bar{x}$, detail coefficients computed on stencils containing $\bar{x}$ satisfy
\begin{equation}
    |d_{j,m}|=\mathcal O(h_j^s),
    \qquad s=\min\{p,N\},
    \label{eq:harten-detail-decay}
\end{equation}
The implicit constant depends on the local derivative bounds, the derivative jump, the prediction operator, and the
feature position relative to the grid. Since $h_{j+1}=h_j/2$, this scaling suggests
\begin{equation}
    |d_{j+1,m'}|\approx 2^{-s}|d_{j,m}|,
    \label{eq:detail_scale_decay}
\end{equation}
when the asymptotic regime has been reached and the nonzero leading coefficients at the two levels are comparable.
Here $m'$ denotes a finer-level coefficient associated with the same local feature. For sufficiently resolved smooth
data, the nominal decay factor is $2^{-N}$. Near a function jump, $p=0$, the detail magnitude is generally comparable
to the jump amplitude. These estimates do not give a uniform lower bound: feature alignment and cancellation can
change the actual interlevel ratio.

Existing multiresolution methods use coefficient thresholding or regularity estimation to guide data representation,
reconstruction, and numerical dissipation. Classical cell-average multiresolution methods compare detail magnitudes with
level-dependent tolerances to control errors introduced by discarding details in compressed or adaptive
representations~\cite{Harten1995CPAM,Castro2016}. Harten's simplified ENO schemes also use prediction errors to
determine where ENO reconstruction is required~\cite{Harten1994JCP,BihariHarten1995}. Costa and Don~\cite{CostaDon2007}
compare detail magnitudes at a single level with a prescribed tolerance to control switching between spectral and WENO
subdomains. Sj\"ogreen and Yee~\cite{SjogreenYee2004} estimate local Lipschitz exponents from detail coefficient
magnitudes across levels and use these estimates to control the added numerical dissipation.

For BVD accuracy preservation, the criterion should retain the high-order reconstruction in sufficiently resolved smooth
regions while permitting nonlinear selection for features with limited regularity. Details associated with these
features may also decrease under refinement. A prescribed, grid-independent magnitude tolerance can therefore eventually
exclude such details, even when their decay remains slow. Conversely, a decay comparison alone does not account for
coefficient magnitude. Details vanish for profiles reproduced exactly by the conservative prediction operator. When the
coefficients are very small, cancellation and roundoff can strongly affect their relative decay.

We therefore combine a grid-dependent magnitude threshold with an interlevel decay condition. The threshold decreases
under grid refinement, but more slowly than detail coefficients in sufficiently smooth regions. These coefficients
therefore fall below the threshold once sufficiently resolved, while details associated with limited regularity may
remain above it. For details exceeding the threshold, the interlevel condition assesses local regularity by comparing
their decay with a prescribed reference rate. Both conditions must hold for preliminary MR activation. This assessment
constrains where BVD comparisons may initiate nonlinear selection, independently of TBV.

For regularity assessment, we use the conservative prediction operator associated with the symmetric $N=5$
average-interpolating wavelet. The symmetric wavelet introduces no prescribed upwind
bias~\cite{Daubechies1992,Mallat2009}. This is the lowest odd prediction order above the fourth-order interface
reconstruction used here. The operator reproduces fine-level averages of polynomials through degree four, and the
resulting detail coefficients have fifth-order decay for sufficiently smooth data.

Starting from the cell averages on the uniform computational grid at level $J$, with spacing $h_J$, we recursively
apply Eq.~\eqref{eq:scalingcoeff} to obtain averages at levels $J-1$ and $J-2$. The detail coefficients at level
$J-1$ are
\begin{equation}
d_{J-1,m}
=\bar f_{J,2m}-\bar f_{J-1,m}
-\sum_{r=1}^{2}\zeta_{2r}
\left(\bar f_{J-1,m-r}-\bar f_{J-1,m+r}\right),
\label{eq:MR_wavelet_coefficient}
\end{equation}
where $\zeta_2=22/128$ and $\zeta_4=-3/128$ follow from the general wavelet construction in our previous
study~\cite{Yang2026}. The same expression, with $J$ replaced by $J-1$, gives the detail coefficients at level $J-2$.

For each computational cell $\mathcal I_l$, the preliminary MR indicator is $\chi_l=1$ if both conditions
\begin{equation}
\begin{aligned}
|d_{J-1,\lfloor l/2\rfloor}|
&>C_{\mathrm{MR}}h_J^2,\\
|d_{J-1,\lfloor l/2\rfloor}|
&>2^{-r_{\mathrm{MR}}}|d_{J-2,\lfloor l/4\rfloor}|
\end{aligned}
\label{eq:MR_detection}
\end{equation}
hold; otherwise, $\chi_l=0$. The coefficient $C_{\mathrm{MR}}>0$ controls the magnitude threshold, and
$r_{\mathrm{MR}}>0$ specifies the reference decay order. The indices associate a computational cell with its details
at the two coarser levels. Both conditions must hold: slow decay alone cannot trigger preliminary MR activation.
The decay condition compares the two detail magnitudes without division and therefore remains defined when
the coarser detail is zero. For fixed input data, increasing
$C_{\mathrm{MR}}$ makes the magnitude condition harder to satisfy. Increasing $r_{\mathrm{MR}}$ lowers the factor
$2^{-r_{\mathrm{MR}}}$ and makes the decay condition easier to satisfy.

We first examine the magnitude threshold from two perspectives: fifth-order detail decay establishes nonactivation
on sufficiently resolved smooth data, while a bound involving the variation of the second derivative explains the
$h_J^2$ scale and the role of $C_{\mathrm{MR}}$. We then discuss the interlevel decay condition.

\paragraph{Magnitude threshold: sufficiently smooth data.}
For $f\in C^5$, the leading term of the detail coefficient is
\begin{equation}
d_{J-1,m}=-\frac5{16}h_J^5 f^{(5)}(x_{J-1,m})+o(h_J^5),
\label{eq:detail_smooth_leading}
\end{equation}
where $x_{J-1,m}$ is the parent-cell center. The following bound gives a sufficient condition for these details to
remain below the magnitude threshold.

\begin{proposition}[Nonactivation on sufficiently resolved smooth data]
\label{prop:MR_smooth}
Let Eq.~\eqref{eq:MR_wavelet_coefficient} be evaluated from exact averages on uniform interior cells.
Let $S_m=[x_{J-1,m}-5h_J,x_{J-1,m}+5h_J]$ be the support of the detail operator.
If $f\in W^{5,\infty}(S_m)$ and $M_{5,m}=\|f^{(5)}\|_{L^\infty(S_m)}$, then
\begin{equation}
    |d_{J-1,m}|\le\frac5{16}h_J^5M_{5,m}.
    \label{eq:detail_smooth_bound}
\end{equation}
Consequently, the preliminary MR indicators associated with this detail coefficient vanish whenever
\begin{equation}
    \frac5{16}M_{5,m}h_J^3\le C_{\mathrm{MR}},
    \label{eq:MR_nonactivation}
\end{equation}
independently of $r_{\mathrm{MR}}$.
\end{proposition}
\begin{proof}
The fifth-order Peano kernel of the detail operator has one sign and $L^1$ norm $5/512$ when scaled by the parent
width $2h_J$; see Appendix~\ref{app:detail_smooth_proof}. This gives Eq.~\eqref{eq:detail_smooth_bound}.
Under Eq.~\eqref{eq:MR_nonactivation}, the first strict inequality in Eq.~\eqref{eq:MR_detection} is false.
\end{proof}

For a fixed smooth function with bounded fifth derivative, the details decrease faster than $C_{\mathrm{MR}}h_J^2$.
Thus, Eq.~\eqref{eq:MR_nonactivation} holds on sufficiently fine grids for any fixed $C_{\mathrm{MR}}>0$. Large
derivatives can still give appreciable details on a coarse grid. The bound assumes exact averages on smooth supports,
including any required ghost-cell extension.

\paragraph{Magnitude threshold: variation of the second derivative.}
The second perspective requires only $f\in W^{2,\infty}(S_m)$. Define the variation of the second derivative as the width of its
essential range over the detail support:
$\kappa_{2,m}=\operatorname*{ess\,sup}_{S_m}f''-\operatorname*{ess\,inf}_{S_m}f''$.
Since the detail operator annihilates quadratic polynomials, its response depends on changes in $f''$ rather than a
constant value of $f''$. Appendix~\ref{app:curvature_bound} establishes
\begin{equation}
    |d_{J-1,m}|\le C_2h_J^2\kappa_{2,m},
    \qquad C_2=\frac{25}{256}+\frac{25}{32(5-\sqrt3)^2}\approx0.17081048.
    \label{eq:detail_curvature_bound}
\end{equation}
The $h_J^2$ factor makes this bound directly comparable to the magnitude threshold. For profiles satisfying a
prescribed bound $\kappa_{2,m}\le K_{\mathrm{curv}}$, choosing $C_{\mathrm{MR}}\ge C_2K_{\mathrm{curv}}$ makes the
magnitude condition false. A sufficiently small variation of $f''$ therefore gives a zero preliminary MR indicator.
The filter fixes $C_2$, but the admissible variation depends on the profiles to be protected, so the bound does not
prescribe a universal $C_{\mathrm{MR}}$.

If $f''$ is continuous, its variation tends to zero as the support shrinks, giving $|d|/h_J^2\to0$. In contrast, a
second-derivative jump gives a nominal $\mathcal O(h_J^2)$ response. The $h_J^2$ threshold remains at the same nominal
scale, so refinement alone does not necessarily exclude this response from the decay comparison. Whether it exceeds the
magnitude threshold still depends on its amplitude and position. This choice therefore excludes faster-decaying smooth
details while retaining the possibility of detecting a second-derivative jump.

The curvature bound interprets this prescribed threshold; it does not supply an automatic local value of
$C_{\mathrm{MR}}$. Setting $C_{\mathrm{MR}}$ from the estimated variation of $f''$ on each stencil could instead raise
the threshold near features that should be detected. Their detail coefficients could then fall below the increased
threshold, preventing preliminary MR activation. We therefore do not use this bound to set the threshold locally. The
interlevel condition further assesses how details above the threshold decay across scales.

\paragraph{Interlevel decay.}

The nominal interlevel factors are $1/32$ for fifth-order smooth-data decay and $1/4$ for second-order decay.
The default $r_{\mathrm{MR}}=3$ gives the intermediate reference factor $1/8$. Compared with $r_{\mathrm{MR}}=2$,
it allows a wider range of slowly decaying coefficients to satisfy the decay condition. The actual comparison also
depends on feature alignment and cancellation, as noted above. The two-level criterion therefore identifies where
BVD comparisons may be initiated to preserve smooth-region accuracy while allowing nonlinear treatment.

Unless stated otherwise, we use $(C_{\mathrm{MR}},r_{\mathrm{MR}})=(1,3)$. Section~\ref{subsec:MR_parameter_sensitivity}
examines these parameters using the isentropic vortex and interacting blast wave problems. Since both conditions in
Eq.~\eqref{eq:MR_detection} are required, changing one parameter may have no effect when the other condition is
unsatisfied.

\begin{figure}[pos=!htbp,abovecap=3pt,belowcap=2pt]
\centering
\includegraphics[width=0.62\textwidth,trim=0bp 19bp 0bp 8bp,clip]{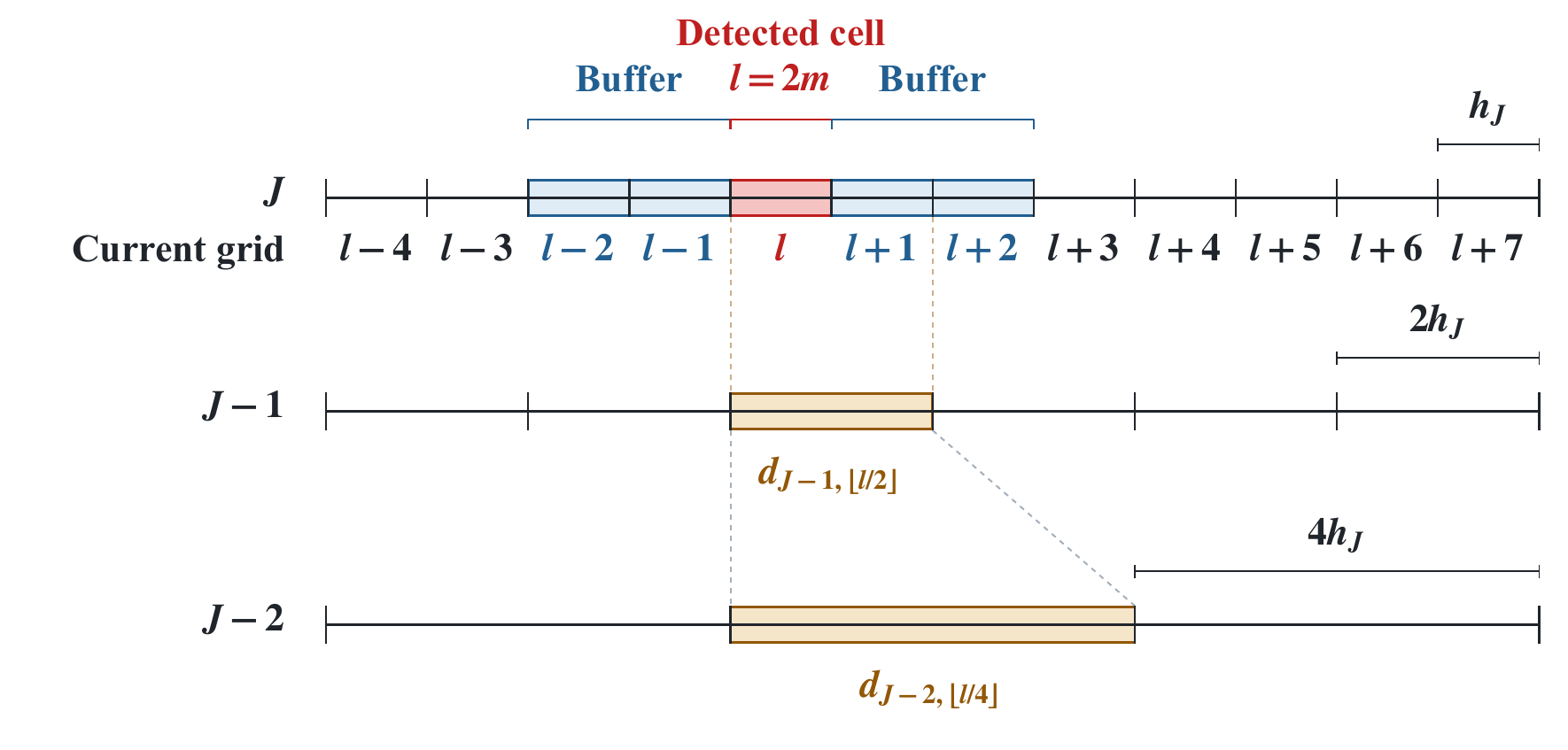}
\caption{Interlevel cell associations and buffer extension for the multiresolution criterion. The red cell at level $J$
is detected by the MR criterion. Yellow regions indicate the associated coarse cells at levels $J-1$ and $J-2$. Blue
regions indicate the buffer of two computational cells on either side of the detected cell at level $J$.}
\label{fig:MRAP}
\end{figure}

We add a buffer of two computational cells on either side of each cell with $\chi_l=1$, as illustrated in
Fig.~\ref{fig:MRAP}. We initialize $\mathcal M_l=0$ and set the mask entries as
\begin{equation}
    \chi_l=1
    \quad\Longrightarrow\quad
    \mathcal M_{l+r}\leftarrow1,
    \qquad r=-2,-1,0,1,2.
    \label{eq:MR_mask}
\end{equation}
The resulting mask $\mathcal M_l$ determines which cells may initiate BVD comparisons. Buffer extension can include a
cell in the mask even when $\chi_l=0$. A first-stage comparison initiated in an adjacent cell can also update the BVD
selection flag of a cell outside the mask. A sufficient condition for retaining the wavelet candidate in a target region
is that the MR indicators vanish over a neighborhood wide enough to exclude both effects.

\begin{remark}
Other independent assessments could constrain BVD, including TVB indicators~\cite{QiuShuWENO2005,QiuShu2005TroubleC}, MP
admissibility checks~\cite{Huynh1997}, and derivative-based smoothness measures~\cite{JiangShu1996}. Their use requires
suitable tolerances or comparisons. Physical contact and shock sensors~\cite{Cham2025Central,Cham2026} target particular
wave families and need not detect a pure shear jump. The present magnitude-and-decay assessment instead applies the same
regularity criterion independently to all characteristic fields.
\end{remark}

For the Euler equations, multiresolution decomposition is first applied componentwise to the conservative cell
averages, giving the detail-coefficient vectors $\boldsymbol d_{J-1,m}$ and $\boldsymbol d_{J-2,m}$. For each cell
$\mathcal I_l$, both vectors are projected using $\mathbf L_l$, evaluated at $\overline{\mathbf U}_l$ and held fixed
over both detail stencils:
\begin{equation}
    \widetilde{\boldsymbol d}_{J-1,l}
    =\mathbf L_l\boldsymbol d_{J-1,\lfloor l/2\rfloor},
    \qquad
    \widetilde{\boldsymbol d}_{J-2,l}
    =\mathbf L_l\boldsymbol d_{J-2,\lfloor l/4\rfloor}.
    \label{eq:MR_characteristic_projection}
\end{equation}
Linearity makes this equivalent to projecting all stencil averages with $\mathbf L_l$ before computing the details.
Computing the detail coefficients of the conservative variables first requires only two detail-vector projections per
computational cell. Under the stated regularity assumptions, the scalar bounds apply to each characteristic component
defined by this fixed projection.

We apply Eqs.~\eqref{eq:MR_detection} and~\eqref{eq:MR_mask} independently to each projected characteristic component,
using the same buffer extension as in the scalar case. The acoustic, contact, and shear masks can therefore differ even
though they use the same magnitude and decay conditions. No separate pressure, entropy, or velocity-divergence sensor is
required for each wave family. These masks control where BVD comparisons may initiate nonlinear selection; they do not
directly determine the final reconstruction candidate or whether shear centering is applied.

The default $C_{\mathrm{MR}}=1$ is used with the eigenvectors in Eqs.~\eqref{eq:eigenmatrices_x}
and~\eqref{eq:eigenmatrices_y} and the coordinates and conservative variables specified in each numerical test. No
additional amplitude normalization is applied to the characteristic variables. Rescaling a left eigenvector by $a\ne0$
leaves the interlevel decay comparison unchanged but requires the corresponding $C_{\mathrm{MR}}$ to be multiplied by
$|a|$ to preserve the magnitude condition. For dimensional variables, $C_{\mathrm{MR}}$ has units of the corresponding
characteristic variable divided by length squared, whereas $r_{\mathrm{MR}}$ is dimensionless.

\subsection{Field-specific selection and BVD-guided shear centering}
\label{subsubsec:Characteristics-specificBVD}

Table~\ref{tab:field_configuration} summarizes the candidates and BVD stages used in each characteristic field. In the
first stage, only cells inside the corresponding MR mask may initiate TBV comparisons. When the alternative candidate
has a smaller TBV, the BVD selection flags of the target cell and its immediate neighbors are updated, including
neighbors outside the MR mask. The contact and shear fields also undergo a second BVD stage, in which sharp THINC
selection updates only the target-cell flag and requires the target cell to lie inside the MR mask. These BVD flag
updates do not alter the MR masks. The masks use the common MR criterion, while the candidates and numbers of BVD stages
depend on the wave properties.

\begin{table}[pos=!htbp,abovecap=3pt,belowcap=2pt]
\centering
\caption{Characteristic-field reconstruction. AIWU4 is the common high-order candidate, and the same MR criterion is
applied independently to each field. Shear-field centering requires both adjacent cells to retain the wavelet candidate
after final BVD selection.}
\label{tab:field_configuration}
\begin{tabular}{llll}
\toprule
Field & Stage 1 alternative & Stage 2 alternative & Final centering \\
\midrule
Acoustic & WENO3-Z & -- & No \\
Contact & THINC, $\beta_s=\ln 3$ & THINC, $\beta_h=1.6$ & No \\
Shear & THINC, $\beta_s=\ln 3$ & THINC, $\beta_h=1.6$ & BVD-guided \\
\bottomrule
\end{tabular}
\end{table}

\noindent\textbf{(1) Acoustic fields.}
The acoustic fields couple pressure and normal-velocity variations. Their compressive waves can steepen into shocks,
so the alternative candidate must suppress oscillations near steep fronts. It must also approximate smooth acoustic
variations adequately when BVD selects it in a locally smooth region. We therefore use WENO3-Z~\cite{Don2013} as the
alternative to AIWU4 in a single BVD stage.

The controlled double-shear-layer comparisons below provide additional support for this choice. With all other
components fixed, replacing WENO3-Z by mild THINC introduces small-scale perturbations along the oblique vorticity
filaments, and van Leer TVD produces larger distortions and localized vorticity concentrations. The WENO3-Z configuration
avoids these visible disturbances at the same resolution. Thus, the acoustic candidate influences the representation of
under-resolved vortical structures as well as shock capturing.

Let $\bar w_l$ denote the cell average of a locally projected acoustic characteristic component. The two WENO-Z
substencil reconstructions for its left state at $x_{l+1/2}$ and their smoothness indicators are
\begin{equation}
\begin{aligned}
p_{l,0} &= \frac{3\bar w_l-\bar w_{l-1}}{2},
&\qquad
\beta_{l,0} &= (\bar w_l-\bar w_{l-1})^2,\\
p_{l,1} &= \frac{\bar w_l+\bar w_{l+1}}{2},
&\qquad
\beta_{l,1} &= (\bar w_{l+1}-\bar w_l)^2.
\end{aligned}
\label{eq:acoustic_WENO3Z_candidates}
\end{equation}
With $\tau_{l,3}=|\beta_{l,0}-\beta_{l,1}|$, the nonlinear weights are~\cite{Don2013}
\begin{equation}
\alpha_{l,k}
=d_k\left[
1+\left(
\frac{\tau_{l,3}}{\beta_{l,k}+\epsilon_{\mathrm W}}
\right)^2
\right],
\qquad
\omega_{l,k}
=\frac{\alpha_{l,k}}{\alpha_{l,0}+\alpha_{l,1}},
\quad k=0,1,
\label{eq:acoustic_WENO3Z_weights}
\end{equation}
where $d_0=1/3$, $d_1=2/3$, and
$\epsilon_{\mathrm W}=10^{-6}$. The reconstructed state is
\begin{equation}
w_{l+1/2}^{L,\mathrm{WENO3Z}}
=\omega_{l,0}p_{l,0}+\omega_{l,1}p_{l,1}.
\label{eq:acoustic_WENO3Z_state}
\end{equation}
The right state is obtained by reversing the stencil.

\noindent\textbf{(2) Contact field.} The linearly degenerate contact field transports entropy and density variations
at the normal fluid velocity. Across a pure contact discontinuity, pressure and velocity remain continuous. Unlike a
compressive acoustic wave, the contact has no nonlinear self-steepening mechanism to counteract numerical broadening.
Its reconstruction must therefore preserve smooth entropy variations while preventing progressive smearing of a jump.

We combine AIWU4 with mild and sharp THINC candidates to retain the contact-resolution properties of two-stage
BVD~\cite{Deng2019,Deng2020,Yang2025AMS}. Stage 1 compares the wavelet reconstruction with mild THINC ($\beta_s=\ln 3$)
and constructs the first-stage states. Stage 2 compares the resulting mixed reconstruction with sharp THINC
($\beta_h=1.6$), which can reduce smearing of the contact discontinuity further. The independent MR mask restricts where
these comparisons may initiate nonlinear selection.

\noindent\textbf{(3) Shear field.} The shear field transports tangential-velocity variations and supports both smooth
shear layers and discontinuous slip lines. These require complementary treatments: limited numerical dissipation for
smooth shear structures and a sharp, nonoscillatory reconstruction across a velocity jump. We use the same AIWU4 and
two-stage THINC configuration as in the contact field, followed by selective centering. THINC supplies the nonlinear
representation near shear discontinuities, while centering acts on interfaces where final BVD selection retains the
wavelet reconstructions on both sides.

An additional centering step is applied after the two-stage BVD selection to reduce numerical dissipation in smooth
shear regions. Previous studies have shown that selectively applying central reconstruction to the shear field in smooth
regions can suppress spurious vortices in under-resolved double-shear-layer simulations~\cite{Cham2025Central,Cham2026}.
Here, the final BVD selection provides the criterion for applying centering. If both cells adjacent to $x_{l+1/2}$
retain the wavelet candidate after the two-stage selection, we define the centered shear-field state as
\begin{equation}
    w_{l+1/2}^{C,W}
    =
    \frac{1}{2}
    \left(
        w_{l+1/2}^{L,W}
        +
        w_{l+1/2}^{R,W}
    \right).
    \label{eq:shear_wavelet_central}
\end{equation}
This centered value is assigned to both the left and right shear-field states at $x_{l+1/2}$. If either adjacent cell
selects a THINC candidate, both the left and right interface states obtained after the two-stage BVD selection are
retained without centering. Stage 1 can update the BVD selection flags of neighboring cells outside the MR mask, while
Stage 2 can subsequently select sharp THINC in a masked target cell. The final flags account for both updates and are
therefore used to determine whether centering is applied.

\subsection{Implementation}
\label{subsubsec:complete_reconstruction}

For reconstruction along either coordinate direction, let $r\in\{\mathrm A^-,\mathrm C,\mathrm S,\mathrm A^+\}$ denote
the two acoustic fields, contact field, and shear field. Their component indices in each direction are specified in
Eqs.~\eqref{eq:characteristic_amplitudes_x} and~\eqref{eq:characteristic_amplitudes_y}. Let $\mathcal
M_l^{(r)}\in\{0,1\}$ be the MR mask for field $r$. We omit the field index from reconstructed states and TBVs when it is
unambiguous. At every Runge--Kutta stage, the following steps are applied to the current cell averages of the
conservative variables.

\noindent\textbf{Step 1: Field-specific masks.} Compute the detail vectors of the conservative variables at levels $J-1$
and $J-2$ using Eq.~\eqref{eq:MR_wavelet_coefficient}. For each computational cell, evaluate $\mathbf L_l$ at the cell
average $\overline{\mathbf U}_l$ and use this same matrix to project both detail vectors according to
Eq.~\eqref{eq:MR_characteristic_projection}. Apply the detection conditions in Eq.~\eqref{eq:MR_detection} and the
buffer extension in Eq.~\eqref{eq:MR_mask} independently to each component to obtain $\mathcal M_l^{(r)}$.

\noindent\textbf{Step 2: Interface characteristic projection.} At $x_{l+1/2}$, form the Roe-averaged state from the
adjacent cell averages $\overline{\mathbf U}_l$ and $\overline{\mathbf U}_{l+1}$. Hold the corresponding characteristic
basis fixed over the reconstruction stencils and project all cell averages required for the left and right interface
states:
\begin{equation}
\overline{\boldsymbol w}_i^{\,[l+1/2]}
=
\mathbf L_{l+1/2}^{\mathrm{Roe}}\overline{\mathbf U}_i.
\label{eq:algorithm_interface_projection}
\end{equation}

\noindent\textbf{Step 3: First-stage selection.} Initialize the BVD selection flags to $\mathrm{flag}^{(r)}(l)=0$ in
every cell. Let $Q=$ WENO3-Z for the acoustic fields and $Q=Ts$ for the contact and shear fields. Compute the wavelet
states using Eq.~\eqref{eq:AIWU4_coefficients}. Obtain the alternative states from
Eqs.~\eqref{eq:acoustic_WENO3Z_candidates}--\eqref{eq:acoustic_WENO3Z_state} for the acoustic fields and
Eqs.~\eqref{eq:LeftTHINC}--\eqref{eq:THINC_auxiliary_parameters}, with $\beta_s=\ln 3$, for the contact and shear
fields. Evaluate their TBVs using Eq.~\eqref{eq:TBV}, and update the BVD selection flags as
\begin{equation}
\mathrm{flag}^{(r)}(l+i)\leftarrow1,\quad i=-1,0,1,
\qquad\text{if }\mathcal M_l^{(r)}=1\text{ and }\mathrm{TBV}_l^Q<\mathrm{TBV}_l^W.
\label{eq:first_stage_marking}
\end{equation}
Complete all first-stage flag updates before changing any states. In cells with flag 1, replace the wavelet
reconstruction by the appropriate first-stage alternative. The states supplied by cell $\mathcal I_l$ are
\begin{equation}
\left(w_{l+1/2}^{L,(1)},w_{l-1/2}^{R,(1)}\right)=
\begin{cases}
\left(w_{l+1/2}^{L,Q},w_{l-1/2}^{R,Q}\right),&\mathrm{flag}^{(r)}(l)=1,\\
\left(w_{l+1/2}^{L,W},w_{l-1/2}^{R,W}\right),&\text{otherwise}.
\end{cases}
\label{eq:first_stage_states}
\end{equation}
A neighbor outside the MR mask can receive flag 1 through these updates; the mask itself is unchanged.
For the acoustic fields, the states in
Eq.~\eqref{eq:first_stage_states} are the final BVD states. Only the contact and shear fields proceed to Step 4.

\noindent\textbf{Step 4: Second-stage selection in contact and shear fields.}
Compute $\mathrm{TBV}_l^{(1)}$ from the mixed first-stage states using Eq.~\eqref{eq:TBVSelect1}. Compute the sharp
THINC states from Eqs.~\eqref{eq:LeftTHINC}--\eqref{eq:THINC_auxiliary_parameters}, with $\beta_h=1.6$, and evaluate
$\mathrm{TBV}_l^{Th}$ using Eq.~\eqref{eq:TBV}. Both TBVs use states evaluated before any second-stage update. Set
\begin{equation}
\mathrm{flag}^{(r)}(l)\leftarrow2,
\qquad\text{if }\mathcal M_l^{(r)}=1\text{ and }\mathrm{TBV}_l^{Th}<\mathrm{TBV}_l^{(1)},
\quad r\in\{\mathrm C,\mathrm S\}.
\label{eq:second_stage_marking}
\end{equation}
Each successful second-stage comparison updates only its target-cell flag. After all comparisons are complete, assign the
final BVD states supplied by each cell as
\begin{equation}
\left(w_{l+1/2}^{L},w_{l-1/2}^{R}\right)=
\begin{cases}
\left(w_{l+1/2}^{L,Th},w_{l-1/2}^{R,Th}\right),&\mathrm{flag}^{(r)}(l)=2,\\
\left(w_{l+1/2}^{L,(1)},w_{l-1/2}^{R,(1)}\right),&\text{otherwise}.
\end{cases}
\label{eq:second_stage_states}
\end{equation}
Flag 0 identifies the wavelet candidate. Flag 1 identifies WENO3-Z in an acoustic field or mild THINC in a contact or
shear field. Flag 2 identifies sharp THINC and occurs only in the contact and shear fields.

\noindent\textbf{Step 5: Final-BVD-guided shear centering.}
For $r=\mathrm S$, use the centered wavelet value in Eq.~\eqref{eq:shear_wavelet_central} only when both adjacent cells
retain the wavelet candidate after Step 4:
\begin{equation}
\begin{aligned}
&\left(w_{l+1/2}^{L},w_{l+1/2}^{R}\right)
\leftarrow\left(w_{l+1/2}^{C,W},w_{l+1/2}^{C,W}\right),
\quad\text{if }\mathrm{flag}^{(\mathrm S)}(l)=\mathrm{flag}^{(\mathrm S)}(l+1)=0.
\end{aligned}
\label{eq:algorithm_shear_admissibility}
\end{equation}
Otherwise, retain both the left and right shear-field interface states obtained after Step 4, as given by
Eq.~\eqref{eq:second_stage_states}.

\noindent\textbf{Step 6: Transformation to conservative variables and numerical flux evaluation.} Collect the final
characteristic components at each interface and transform them back to the left and right interface states in
conservative variables using the same interface basis as in Eq.~\eqref{eq:algorithm_interface_projection}. Evaluate the
numerical flux as in Eq.~\eqref{eq:RiemannSolver}.

On a Cartesian grid, apply the same procedure in the $x$- and $y$-directions using the corresponding characteristic
basis and grid spacing. Each face-averaged flux is approximated by a single evaluation at the face midpoint. For smooth
nonlinear systems, this midpoint quadrature generally limits the two-dimensional spatial accuracy to second order, even
when the reconstructed interface states have higher-order accuracy. For linear systems, the formulation can retain the
higher order of the reconstruction~\cite{Zhang2011FVM}.

The dyadic hierarchy specifies the spacing ratio between successive levels; it does not require the physical grid
spacing to equal $2^{-J}$. A uniform grid with spacing $\Delta x$ is designated as level $J$, with $h_J=\Delta x$.
Pairwise averaging constructs auxiliary levels with spacings $2\Delta x$ and $4\Delta x$. The magnitude threshold uses
$h_J=\Delta x$, while the conservative prediction weights and interlevel comparison remain unchanged. These auxiliary
levels are used only for regularity assessment; the governing equations are evolved on the original grid.

The three operations have complementary roles. The MR mask constrains BVD initiation to retain the high-order
reconstruction in sufficiently resolved smooth regions. Field-specific alternatives provide nonlinear reconstruction
near shocks and contact or shear discontinuities. The final shear-field BVD selection flags determine where centering is
applied. The numerical tests below examine these roles separately and assess their combined effect in multidimensional
wave interactions.

\section{Numerical results}
\label{sec:Numerical_results}

We compare the proposed scheme with conventional $\mathrm{AIW_4T_2\text{-}BVD}$, the fifth-order WENO-Z scheme
(WENO5-Z)~\cite{Don2013}, the low-dissipation finite-volume TENO scheme (TENO5-LFV)~\cite{Fu2019}, and the fifth-order
wave-appropriate scheme (WA-5)~\cite{Cham2026}. Unless stated otherwise, we use the HLLC approximate Riemann
solver~\cite{Toro2013}, third-order SSP Runge--Kutta integration~\cite{Gottlieb2001}, a CFL number of $0.4$, and
$\gamma=1.4$.

``Present'' denotes the complete scheme. ``Present without MR'' removes the MR constraint on BVD initiation, allowing
comparisons to initiate in every cell. ``Present without SC'' omits selective shear-field centering (SC). All other
components are unchanged in each variant. For accuracy comparisons, AIWU4 and ``Present linear'' serve as the linear
counterparts of conventional wavelet BVD and the proposed scheme, respectively. AIWU4 uses wavelet upwind reconstruction
in every characteristic field, whereas ``Present linear'' differs only in using centered wavelet reconstruction in the
shear field.

The $L^1$ and $L^\infty$ errors are computed for each solution component as
\begin{equation}
\|E\|_{L^1}
=
\sum_l
\left|\bar u_l^s-\bar u_l^e\right|\,|\mathcal{I}_l|,
\qquad
\|E\|_{L^\infty}
=
\max_l
\left|\bar u_l^s-\bar u_l^e\right|,
\label{eq:errornorms}
\end{equation}
where $\bar u_l^e$ and $\bar u_l^s$ are the exact and numerical cell averages over $\mathcal{I}_l$, respectively. Here,
$|\mathcal{I}_l|$ denotes the cell length in one dimension and the cell area in two dimensions.

\subsection{Recovery of smooth-flow accuracy}
\label{subsec:smooth_accuracy}

Each nonlinear scheme is compared with its linear counterpart to determine whether candidate selection introduces
additional error. All tests in this subsection use a CFL number of $1/16$ to reduce temporal errors. The one-dimensional
simple wave tests recovery of fourth-order accuracy in a nonlinear flow. Two-dimensional density advection tests
high-order transport when the evolution reduces to a linear problem. The isentropic vortex tests whether the proposed
selection preserves the accuracy of the two-dimensional midpoint-flux formulation for a smooth nonlinear flow.

\subsubsection{One-dimensional periodic isentropic simple-wave problem}
\label{subsec:isentropic_simple_wave}

We compare the proposed scheme with AIWU4, conventional $\mathrm{AIW_4T_2\text{-}BVD}$, and Present without MR to assess
smooth-region accuracy preservation.

The computational domain is $[0,2]$, with periodic boundary conditions. The initial density is
\begin{equation}
\rho_0(x)
=
1-A\exp\left[
-\left(
\frac{\sin\!\left[\pi(x-\delta)\right]}{w}
\right)^2
\right],
\label{eq:simple_wave_density}
\end{equation}
where $A=0.2$ and $w=0.45$. The phase shift $\delta=0.3$ is fixed for all grid resolutions. The initial pressure and
velocity are prescribed as
\begin{equation}
p_0(x)=\rho_0(x)^\gamma,
\qquad
u_0(x)=\frac{2}{\gamma-1}
\left[
\sqrt{\gamma\rho_0(x)^{\gamma-1}}-\sqrt{\gamma}
\right],
\label{eq:simple_wave_initial_state}
\end{equation}
These conditions give $p_0/\rho_0^\gamma=1$ and a constant Riemann invariant $u_0-2c_0/(\gamma-1)$, where
$c_0=\sqrt{\gamma p_0/\rho_0}$. They define a right-running isentropic simple wave. The characteristic speed $u+c$
varies across the profile, causing its compressive portion to steepen during propagation. The solution is evaluated at
$t=0.2$, before shock formation. The exact solution at $(x,t)$ is obtained by solving $x=\xi+[u_0(\xi)+c_0(\xi)]t$ for
the initial characteristic footpoint $\xi$ and evaluating the initial data there. The initial profiles are extended
periodically when solving this relation.

Table~\ref{tab:isentropic_simple_wave} shows that the proposed scheme and AIWU4 give identical errors at the reported
precision on every grid. Under refinement, the proposed scheme recovers fourth-order convergence in both norms.
Conventional $\mathrm{AIW_4T_2\text{-}BVD}$ and Present without MR have larger errors on the finer grids and reduced
convergence rates. On the final refinement, their $L^\infty$ orders are 2.51 and 2.92, respectively, and their $L^1$
orders are 2.04 and 2.38. This comparison demonstrates that MR-based accuracy preservation recovers the accuracy of the
underlying high-order reconstruction during nonlinear evolution.

\begin{table}[pos=!htbp,abovecap=3pt,belowcap=2pt]
\centering
\small
\caption{Density errors and convergence orders for the one-dimensional periodic isentropic simple-wave problem at
$t=0.2$. The proposed scheme and AIWU4 agree at the reported precision and are grouped together.}
\label{tab:isentropic_simple_wave}
\begin{tabular}{lccccc}
\toprule
Scheme & $N_x$ & $L^\infty$ error & $L^\infty$ order
        & $L^1$ error & $L^1$ order \\
\midrule
\multirow{5}{*}{Present / AIWU4}
& $64$   & $1.943\times10^{-3}$ & --   & $4.740\times10^{-4}$ & --   \\
& $128$  & $2.727\times10^{-4}$ & 2.83 & $3.637\times10^{-5}$ & 3.70 \\
& $256$  & $2.310\times10^{-5}$ & 3.56 & $2.377\times10^{-6}$ & 3.94 \\
& $512$  & $1.431\times10^{-6}$ & 4.01 & $1.437\times10^{-7}$ & 4.05 \\
& $1024$ & $8.924\times10^{-8}$ & 4.00 & $8.940\times10^{-9}$ & 4.01 \\
\midrule
\multirow{5}{*}{$\mathrm{AIW_4T_2\text{-}BVD}$}
& $64$   & $2.000\times10^{-3}$ & --   & $4.823\times10^{-4}$ & --   \\
& $128$  & $2.956\times10^{-4}$ & 2.76 & $4.209\times10^{-5}$ & 3.52 \\
& $256$  & $2.964\times10^{-5}$ & 3.32 & $4.618\times10^{-6}$ & 3.19 \\
& $512$  & $3.262\times10^{-6}$ & 3.18 & $7.501\times10^{-7}$ & 2.62 \\
& $1024$ & $5.730\times10^{-7}$ & 2.51 & $1.829\times10^{-7}$ & 2.04 \\
\midrule
\multirow{5}{*}{Present without MR}
& $64$   & $1.976\times10^{-3}$ & --   & $4.736\times10^{-4}$ & --   \\
& $128$  & $2.831\times10^{-4}$ & 2.80 & $3.900\times10^{-5}$ & 3.60 \\
& $256$  & $2.721\times10^{-5}$ & 3.38 & $3.400\times10^{-6}$ & 3.52 \\
& $512$  & $2.231\times10^{-6}$ & 3.61 & $3.840\times10^{-7}$ & 3.15 \\
& $1024$ & $2.944\times10^{-7}$ & 2.92 & $7.394\times10^{-8}$ & 2.38 \\
\bottomrule
\end{tabular}
\end{table}

\subsubsection{Advection of a density perturbation}
\label{subsec:density_perturbation}
We consider the advection of a smooth density perturbation to assess the accuracy of the proposed scheme for the
two-dimensional Euler equations. The initial conditions are $\rho(x,y,0)=1+0.2\sin[\pi(x+y)]$, $u(x,y,0)=0.7$,
$v(x,y,0)=0.3$, and $p(x,y,0)=1$. The computational domain is $[-1,1]\times[-1,1]$, with periodic boundary conditions in
both directions. The exact solution is $\rho(x,y,t)=1+0.2\sin(\pi(x+y-t))$, $u(x,y,t)=0.7$, $v(x,y,t)=0.3$, and
$p(x,y,t)=1$.

Table~\ref{tab:density_wave_accuracy} reports the density errors and convergence orders at $t=2.0$, where $N_x$ and
$N_y$ denote the numbers of cells in the two coordinate directions. The proposed scheme, conventional
$\mathrm{AIW_4T_2\text{-}BVD}$, and their linear counterparts give identical results at the reported precision, so only
the results for the proposed scheme are listed. Constant pressure and velocity reduce the density evolution to
constant-coefficient advection. The observed fourth-order convergence verifies high-order transport in this effectively
linear setting.

\begin{table}[pos=!htbp,abovecap=3pt,belowcap=2pt]
\centering
\caption{Density errors and convergence orders for density perturbation advection. Only the proposed scheme is reported,
as the proposed scheme, the conventional $\mathrm{AIW_4T_2\text{-}BVD}$ scheme, and their corresponding linear schemes
yield identical results at the reported precision.}
\label{tab:density_wave_accuracy}
\begin{tabular*}{0.9\linewidth}{@{\extracolsep{\fill}}ccccc@{}}
\toprule
$N_x\times N_y$ & $L^\infty$ error & $L^\infty$ order & $L^1$ error & $L^1$ order \\
\midrule
$32\times32$   & $3.677\times10^{-5}$  & --   & $9.413\times10^{-5}$  & --   \\
$64\times64$   & $2.294\times10^{-6}$  & 4.00 & $5.850\times10^{-6}$  & 4.01 \\
$128\times128$ & $1.433\times10^{-7}$  & 4.00 & $3.651\times10^{-7}$  & 4.00 \\
$256\times256$ & $8.957\times10^{-9}$  & 4.00 & $2.281\times10^{-8}$  & 4.00 \\
$512\times512$ & $5.615\times10^{-10}$ & 4.00 & $1.425\times10^{-9}$  & 4.00 \\
\bottomrule
\end{tabular*}
\end{table}

\subsubsection{Two-dimensional isentropic vortex problem}
\label{subsec:Isentropic_Vortex}
The isentropic vortex~\cite{Ii2009,Hu1999ISV} is used to verify accuracy preservation for a smooth nonlinear
two-dimensional flow. A uniform background state $(\rho,u,v,p)=(1,1,1,1)$ advects the vortex. The initial perturbations
are defined as
\begin{equation}
\begin{aligned}
(\delta u,\delta v)^{\mathsf T}
&=
\frac{\epsilon}{2\pi}
\exp\left(\frac{1-r^2}{2}\right)
(-y,x)^{\mathsf T},\\
\delta T
&=
-\frac{(\gamma-1)\epsilon^2}{8\gamma\pi^2}
\exp(1-r^2),
\qquad
\delta S=0,
\end{aligned}
\end{equation}
where $r^2=x^2+y^2$, $T=p/\rho$, $S=p/\rho^\gamma$, and $\epsilon=5$. The initial primitive variables are consequently
given by $u=1+\delta u$, $v=1+\delta v$, $\rho=(1+\delta T)^{1/(\gamma-1)}$, and $p=(1+\delta T)^{\gamma/(\gamma-1)}$.
The computational domain is $[-5,5]^2$, with periodic boundary conditions imposed in both directions. The final
simulation time is $t=2.0$. 

Table~\ref{tab:isentropic_vortex_conventional} compares conventional $\mathrm{AIW_4T_2\text{-}BVD}$ with its linear
counterpart, AIWU4. The linear scheme approaches second-order convergence in both norms, consistent with the midpoint
face quadrature used for smooth nonlinear systems~\cite{Zhang2011FVM}. Conventional BVD produces larger errors, and its
$L^\infty$ orders are 1.37 and 1.44 on the final two refinements. On the $1280\times1280$ grid, its $L^\infty$ and $L^1$
errors are approximately 11.5 and 2.4 times those of AIWU4, respectively. The accuracy loss is therefore more pronounced
in the maximum norm.

\begin{table}[pos=!htbp,abovecap=3pt,belowcap=2pt]
\centering
\small
\caption{Density errors and convergence orders for the isentropic vortex problem at $t=2.0$ obtained with the
conventional wavelet BVD scheme and its underlying linear wavelet scheme. The CFL number is $1/16$.}
\label{tab:isentropic_vortex_conventional}
\begingroup
\setlength{\tabcolsep}{3pt}
\begin{tabular*}{\linewidth}{@{\extracolsep{\fill}}c*{8}{c}@{}}
\toprule
& \multicolumn{4}{c}{$\mathrm{AIW_4T_2\text{-}BVD}$} & \multicolumn{4}{c}{$\mathrm{AIWU4}$} \\
\cmidrule(lr){2-5}\cmidrule(lr){6-9}
$N_x\times N_y$
& $L^\infty$ error & Order & $L^1$ error & Order
& $L^\infty$ error & Order & $L^1$ error & Order \\
\midrule
$40\times40$ & $7.770\times10^{-3}$ & -- & $4.734\times10^{-2}$ & -- & $3.430\times10^{-3}$ & -- & $2.793\times10^{-2}$ & -- \\
$80\times80$ & $2.534\times10^{-3}$ & 1.62 & $1.157\times10^{-2}$ & 2.03 & $6.680\times10^{-4}$ & 2.36 & $6.009\times10^{-3}$ & 2.22 \\
$160\times160$ & $6.486\times10^{-4}$ & 1.97 & $2.996\times10^{-3}$ & 1.95 & $1.512\times10^{-4}$ & 2.14 & $1.490\times10^{-3}$ & 2.01 \\
$320\times320$ & $1.879\times10^{-4}$ & 1.79 & $7.715\times10^{-4}$ & 1.96 & $3.720\times10^{-5}$ & 2.02 & $3.726\times10^{-4}$ & 2.00 \\
$640\times640$ & $7.266\times10^{-5}$ & 1.37 & $2.050\times10^{-4}$ & 1.91 & $9.281\times10^{-6}$ & 2.00 & $9.318\times10^{-5}$ & 2.00 \\
$1280\times1280$ & $2.670\times10^{-5}$ & 1.44 & $5.541\times10^{-5}$ & 1.89 & $2.319\times10^{-6}$ & 2.00 & $2.330\times10^{-5}$ & 2.00 \\
\bottomrule
\end{tabular*}
\endgroup
\end{table}

Table~\ref{tab:isentropic_vortex_present} compares the proposed scheme with Present linear and Present without MR. The
errors of the proposed scheme agree with those of Present linear to the reported precision, and the convergence rates
approach second order in both norms. When MR-based accuracy preservation is removed, the $L^\infty$ orders decrease to
1.21 and 1.04 on the two finest grids. On the finest grid, the $L^\infty$ and $L^1$ errors of Present without MR are
approximately 15.3 and 2.4 times those of the proposed scheme. These comparisons show that the MR criterion preserves
the accuracy of the underlying linear discretization in this smooth nonlinear flow.

\begin{table}[pos=!htbp,abovecap=3pt,belowcap=2pt]
\centering
\small
\caption{Density errors and convergence orders for the isentropic vortex problem at $t=2.0$ obtained with the proposed
scheme and Present without MR. Present and Present linear agree at the reported precision and are grouped together.
The CFL number is $1/16$.}
\label{tab:isentropic_vortex_present}
\begingroup
\setlength{\tabcolsep}{3pt}
\begin{tabular*}{\linewidth}{@{\extracolsep{\fill}}c*{8}{c}@{}}
\toprule
& \multicolumn{4}{c}{Present / Present linear}
& \multicolumn{4}{c}{Present without MR} \\
\cmidrule(lr){2-5}\cmidrule(lr){6-9}
$N_x\times N_y$
& $L^\infty$ error & Order & $L^1$ error & Order
& $L^\infty$ error & Order & $L^1$ error & Order \\
\midrule
$40\times40$ & $3.012\times10^{-3}$ & -- & $2.622\times10^{-2}$ & -- & $8.792\times10^{-3}$ & -- & $4.797\times10^{-2}$ & -- \\
$80\times80$ & $6.428\times10^{-4}$ & 2.23 & $5.999\times10^{-3}$ & 2.13 & $2.439\times10^{-3}$ & 1.85 & $1.158\times10^{-2}$ & 2.05 \\
$160\times160$ & $1.502\times10^{-4}$ & 2.10 & $1.489\times10^{-3}$ & 2.01 & $6.986\times10^{-4}$ & 1.80 & $3.001\times10^{-3}$ & 1.95 \\
$320\times320$ & $3.735\times10^{-5}$ & 2.01 & $3.726\times10^{-4}$ & 2.00 & $1.736\times10^{-4}$ & 2.01 & $7.681\times10^{-4}$ & 1.97 \\
$640\times640$ & $9.431\times10^{-6}$ & 1.99 & $9.319\times10^{-5}$ & 2.00 & $7.491\times10^{-5}$ & 1.21 & $2.049\times10^{-4}$ & 1.91 \\
$1280\times1280$ & $2.381\times10^{-6}$ & 1.99 & $2.330\times10^{-5}$ & 2.00 & $3.646\times10^{-5}$ & 1.04 & $5.555\times10^{-5}$ & 1.88 \\
\bottomrule
\end{tabular*}
\endgroup
\end{table}

\subsection{Sharp contact and shear transport}
\label{subsec:discontinuity_transport}

The following tests examine whether accuracy preservation and selective centering retain the sharp discontinuity
resolution supplied by THINC. The two interacting blast waves contain a contact discontinuity within a strong shock
interaction. The shear-advection problem contains only tangential-velocity jumps, allowing the centering rule to be
examined without shocks or contact-field variations.
\subsubsection{Two interacting blast waves}
\label{subsec:TBW}
The two interacting blast wave problem~\cite{Woodward1984} involves complex interactions among strong shocks, contact
discontinuities, and rarefaction waves. This benchmark is used to assess the robustness of the proposed scheme and its
ability to sharply resolve contact discontinuities. The initial condition is given by
\begin{equation}
(\rho_0,u_0,p_0)=
\begin{cases}
(1,\,0,\,1000), & 0 \leq x < 0.1,\\
(1,\,0,\,0.01), & 0.1 \leq x < 0.9,\\
(1,\,0,\,100), & 0.9 \leq x < 1 .
\end{cases}
\end{equation}
Reflecting boundary conditions are imposed at \(x=0\) and \(x=1\), following Ref.~\cite{HARTEN1987}. The final
computational time is $t=0.038$.

\begin{figure}[pos=!htbp,abovecap=3pt,belowcap=2pt]
\centering

\begin{minipage}{0.46\textwidth}
\centering
\includegraphics[width=\linewidth,trim=0bp 0bp 0bp 7bp,clip]{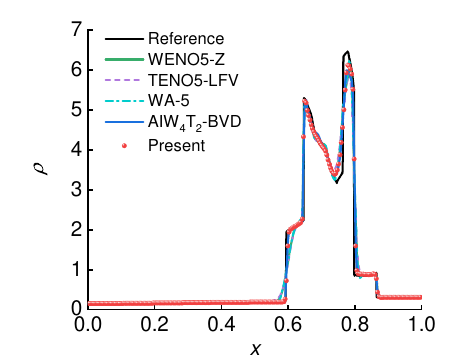}\par
\vspace{-2mm}
{\footnotesize\textbf{(a)} $N_x=256$.}
\end{minipage}
\hfill
\begin{minipage}{0.46\textwidth}
\centering
\includegraphics[width=\linewidth,trim=0bp 0bp 0bp 7bp,clip]{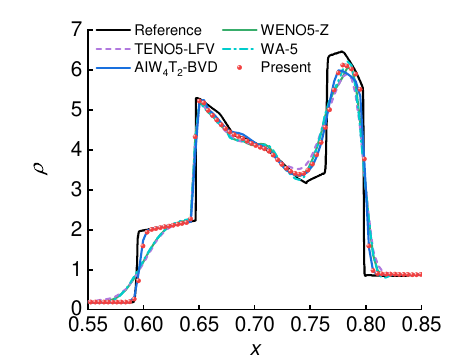}\par
\vspace{-2mm}
{\footnotesize\textbf{(b)} $N_x=256$, enlarged view.}
\end{minipage}

\vspace{0.3em}

\begin{minipage}{0.46\textwidth}
\centering
\includegraphics[width=\linewidth,trim=0bp 0bp 0bp 7bp,clip]{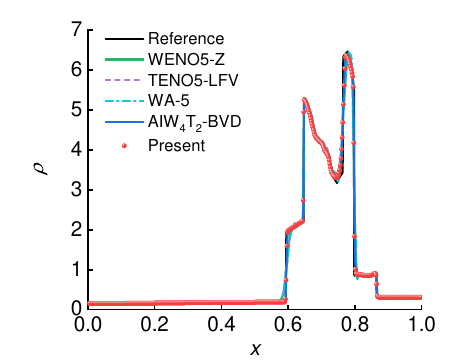}\par
\vspace{-2mm}
{\footnotesize\textbf{(c)} $N_x=512$.}
\end{minipage}
\hfill
\begin{minipage}{0.46\textwidth}
\centering
\includegraphics[width=\linewidth,trim=0bp 0bp 0bp 7bp,clip]{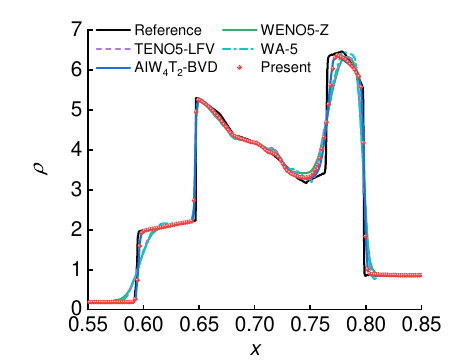}\par
\vspace{-2mm}
{\footnotesize\textbf{(d)} $N_x=512$, enlarged view.}
\end{minipage}

\caption{Density profiles for the two interacting blast wave problem at $t=0.038$. The proposed scheme is compared with
the $\mathrm{AIW_4T_2\text{-}BVD}$, WENO5-Z, TENO5-LFV, and WA-5 schemes.}
\label{fig:TBWcomparison}
\end{figure}

Figure~\ref{fig:TBWcomparison} compares the density profiles on the $N_x=256$ and $512$ grids. The reference solution is
computed using WENO5-JS on a uniform grid with $16384$ cells~\cite{JiangShu1996}. To quantify contact-discontinuity
resolution near $x=0.60$, we count cells satisfying $0.27599\le\bar\rho_i\le1.86949$ within $0.55\le x_i\le0.635$. These
thresholds correspond to 5\%--95\% of the density jump estimated from the reference solution and are used for all
schemes and both grids.

Table~\ref{tab:TBW_contact_cells} reports the cell counts obtained using this criterion. On both grids, two cells fall
within the prescribed density range for the proposed scheme, compared with three for conventional wavelet BVD. The
counts for WENO5-Z, TENO5-LFV, and WA-5 range from 10 to 14. These results show that the proposed scheme retains the
sharp contact-discontinuity resolution of conventional wavelet BVD, with substantially less numerical smearing than
WENO5-Z, TENO5-LFV, and WA-5. The density profiles on both grids also show that the proposed scheme resolves the upper
corner of the density drop near $x=0.80$ more clearly and captures a steeper transition than WENO5-Z, TENO5-LFV, and
WA-5.

\begin{table}[pos=!htbp,abovecap=3pt,belowcap=2pt]
\centering
\small
\caption{Cell counts within 5\%--95\% of the reference density jump across the contact discontinuity near $x=0.60$ for
the two interacting blast wave problem at $t=0.038$, obtained with different numerical schemes.}
\label{tab:TBW_contact_cells}
\begin{tabular}{lcc}
\toprule
Scheme & $N_x=256$ & $N_x=512$ \\
\midrule
Present                       & 2  & 2  \\
$\mathrm{AIW_4T_2\text{-}BVD}$ & 3  & 3  \\
WENO5-Z                       & 10 & 14 \\
TENO5-LFV                     & 12 & 11 \\
WA-5                          & 10 & 12 \\
\bottomrule
\end{tabular}
\end{table}

\subsubsection{Advection of a shear discontinuity}
\label{subsec:ASD}

In this test, density, pressure, and normal velocity are uniform, while tangential velocity is discontinuous. We use
periodic advection of these shear discontinuities to assess whether selective centering preserves a sharp,
nonoscillatory transition.

The computational domain is $\Omega=[0,1]\times[0,1]$, with periodic boundary conditions in both directions. The initial
condition is independent of $y$ and is prescribed as
\begin{equation}
    (\rho,u,v,p)=\bigl(1,1,v_0(x),1\bigr),
\end{equation}
where
\begin{equation}
    v_0(x)=
    \begin{cases}
        0.5,  & 0.25\leq x<0.75,\\
        -0.5, & \text{otherwise}.
    \end{cases}
\end{equation}
The exact solution consists of two shear discontinuities advected in the positive $x$-direction at unit speed:
\begin{equation}
    (\rho,u,v,p)
    =\bigl(1,1,v_0(x-t),1\bigr),
\end{equation}
where $v_0$ is extended periodically with period 1. Thus, the density, pressure, and normal velocity remain constant,
while the tangential-velocity profile undergoes periodic translation without changing shape.

The proposed scheme is compared with the WA-5 and Wave-MP schemes developed by
Chamarthi~\cite{Cham2025Central,Cham2026}. WA-5 uses sixth-order central reconstruction in the shear fields when its
Ducros-type shock sensor is inactive and activates nonlinear MP limiting when the sensor is triggered~\cite{Cham2026}.
Wave-MP instead applies a monotonicity-preserving admissibility criterion directly to the central reconstruction and
applies nonlinear MP limiting when this criterion is violated~\cite{Cham2025Central}.

\begin{figure}[pos=!htbp,abovecap=3pt,belowcap=2pt]
\centering
\begin{minipage}{0.46\textwidth}
\centering
\includegraphics[width=\linewidth,trim=0bp 0bp 0bp 6bp,clip]{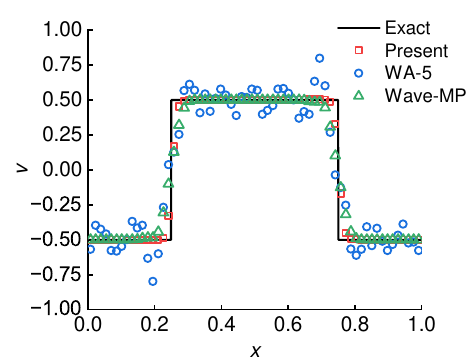}\par
\includegraphics[width=\linewidth,trim=0bp 1bp 0bp 2bp,clip]{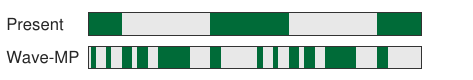}\par
\vspace{-2mm}

{\footnotesize\textbf{(a)} $t=5$.}
\end{minipage}
\hfill
\begin{minipage}{0.46\textwidth}
\centering
\includegraphics[width=\linewidth,trim=0bp 0bp 0bp 6bp,clip]{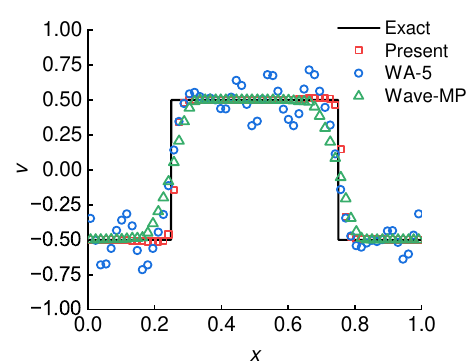}\par
\includegraphics[width=\linewidth,trim=0bp 1bp 0bp 2bp,clip]{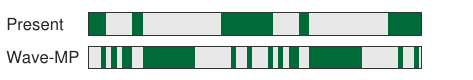}\par
\vspace{-2mm}

{\footnotesize\textbf{(b)} $t=20$.}
\end{minipage}

\caption{Tangential-velocity profiles and shear-field centering indicators for the advection of a shear discontinuity on
a $64\times64$ grid. The proposed scheme is compared with WA-5 and Wave-MP. In the indicator strips, green and gray
denote centered and noncentered reconstruction, respectively. The WA-5 centering indicator is omitted because its shear
field is centrally reconstructed throughout the domain in this problem.}
\label{fig:ASDcomparison}
\end{figure}

Figure~\ref{fig:ASDcomparison} shows the tangential-velocity profiles and shear-field centering indicators at $t=5$ and
$20$ on a $64\times64$ grid. The proposed scheme remains nonoscillatory and gives sharper transitions than Wave-MP,
particularly at $t=20$. Its indicators show that centering is disabled near both velocity jumps and retained in parts of
the constant-state regions. Wave-MP exhibits more frequent spatial switching between central and MP-limited
reconstruction.

In WA-5, uniform pressure and vanishing velocity divergence leave the Ducros-type shock sensor inactive. Central
reconstruction is therefore applied throughout the shear field, producing oscillations near the velocity jumps; its
centering indicator is omitted from the figure. Wave-MP suppresses oscillations by applying MP limiting where the
central reconstruction violates its admissibility condition. In the proposed scheme, the final BVD selection flags
disable centering whenever either adjacent cell selects THINC, retaining both BVD-selected interface states near the
velocity jumps.

\subsection{Vortical structures and selective centering}
\label{subsec:vortical_resolution}

The next two tests examine the development of vortical structures. The double shear layer provides smooth initial data
and a refined reference solution. Controlled variants are used to assess the acoustic candidate and shear centering.
Rayleigh--Taylor instability then examines their combined effect when a contact discontinuity deforms and secondary
roll-ups develop.
\subsubsection{Periodic double shear layer problem}
\label{subsec:DSL}

The periodic double shear layer consists of two initially parallel shear layers that roll up into two primary vortices
by $t=1$~\cite{Cham2025Central,Cham2026}. Under-resolved simulations can generate spurious vortices along thin
filaments~\cite{Brown1995,Minion1997,Drikakis2001,Feng2024}. We use this problem to assess the effects of the
acoustic-field candidate and BVD-guided shear-field centering on these numerical artifacts.

The inviscid problem is posed on $\Omega=[0,1]^2$ with periodic boundary conditions.
The initial conditions are given by~\cite{Cham2026}
\begin{equation}
\begin{aligned}
\rho(x,y,0) &= 1, \qquad
p(x,y,0) = \frac{1}{\gamma\mathrm{Ma}^{2}},\\
u(x,y,0) &=
\begin{cases}
\tanh[\theta(y-0.25)], & y\leq 0.5,\\
\tanh[\theta(0.75-y)], & y>0.5,
\end{cases}\\
v(x,y,0) &= 0.05\sin[2\pi(x+0.25)],
\end{aligned}
\label{eq:double_shear_initial}
\end{equation}
where $\mathrm{Ma}=0.1$ and $\theta = 80$ controls the initial shear-layer thickness.

\begin{figure}[pos=!htbp,abovecap=3pt,belowcap=2pt]
\centering

\begin{minipage}[t]{0.31\textwidth}
\centering
\includegraphics[width=\linewidth,trim=0bp 1bp 0bp 2bp,clip]{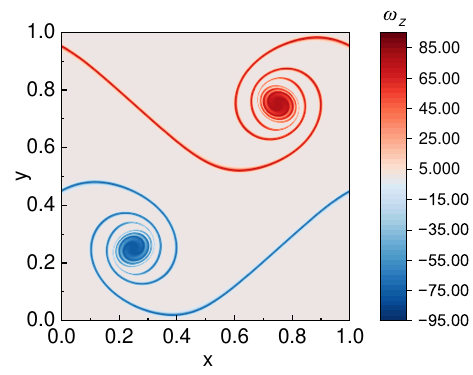}\par
\vspace{-2mm}
{\footnotesize\textbf{(a)} Reference.}
\end{minipage}
\hfill
\begin{minipage}[t]{0.31\textwidth}
\centering
\includegraphics[width=\linewidth,trim=0bp 1bp 0bp 2bp,clip]{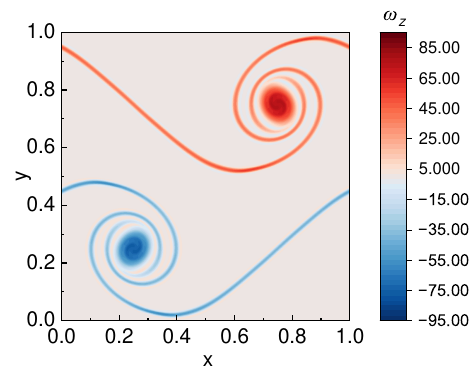}\par
\vspace{-2mm}
{\footnotesize\textbf{(b)} Present.}
\end{minipage}
\hfill
\begin{minipage}[t]{0.31\textwidth}
\centering
\includegraphics[width=\linewidth,trim=0bp 1bp 0bp 2bp,clip]{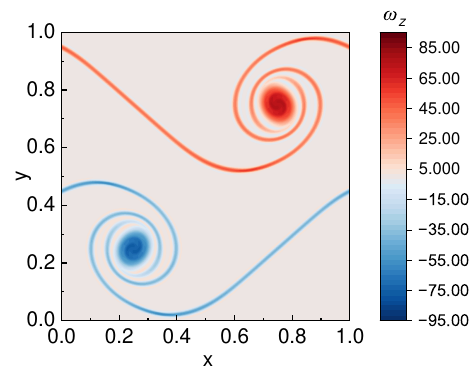}\par
\vspace{-2mm}
{\footnotesize\textbf{(c)} Present without MR.}
\end{minipage}

\medskip

\begin{minipage}[t]{0.31\textwidth}
\centering
\includegraphics[width=\linewidth,trim=0bp 1bp 0bp 2bp,clip]{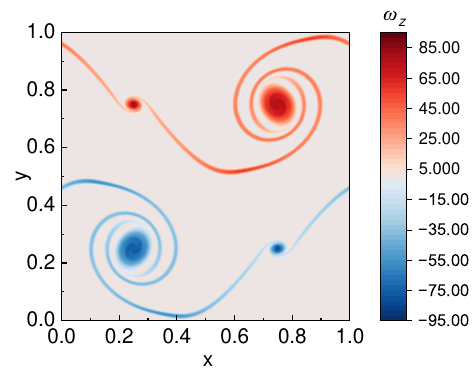}\par
\vspace{-2mm}
{\footnotesize\textbf{(d)} Present without SC.}
\end{minipage}
\hfill
\begin{minipage}[t]{0.31\textwidth}
\centering
\includegraphics[width=\linewidth,trim=0bp 1bp 0bp 2bp,clip]{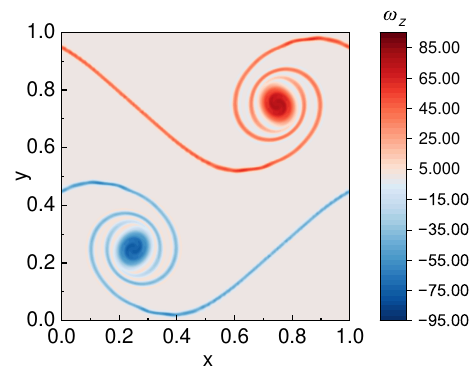}\par
\vspace{-2mm}
{\footnotesize\textbf{(e)} Present with THINC.}
\end{minipage}
\hfill
\begin{minipage}[t]{0.31\textwidth}
\centering
\includegraphics[width=\linewidth,trim=0bp 1bp 0bp 2bp,clip]{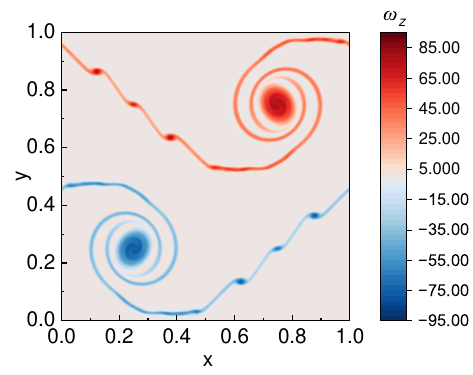}\par
\vspace{-2mm}
{\footnotesize\textbf{(f)} Present with van Leer TVD.}
\end{minipage}

\medskip

\begin{minipage}[t]{0.31\textwidth}
\centering
\includegraphics[width=\linewidth,trim=0bp 1bp 0bp 2bp,clip]{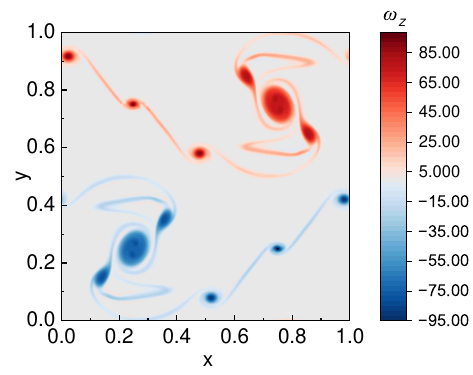}\par
\vspace{-2mm}
{\footnotesize\textbf{(g)}
$\mathrm{AIW_4T_2\text{-}BVD}$.}
\end{minipage}
\hfill
\begin{minipage}[t]{0.31\textwidth}
\centering
\includegraphics[width=\linewidth,trim=0bp 1bp 0bp 2bp,clip]{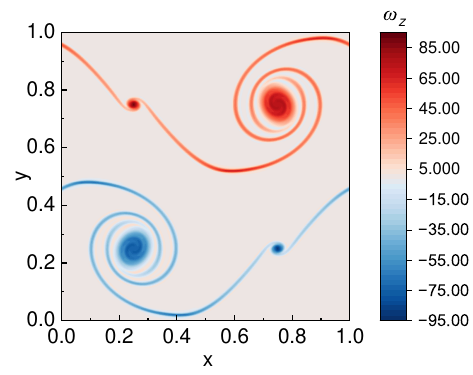}\par
\vspace{-2mm}
{\footnotesize\textbf{(h)} WENO5-Z.}
\end{minipage}
\hfill
\begin{minipage}[t]{0.31\textwidth}
\centering
\includegraphics[width=\linewidth,trim=0bp 1bp 0bp 2bp,clip]{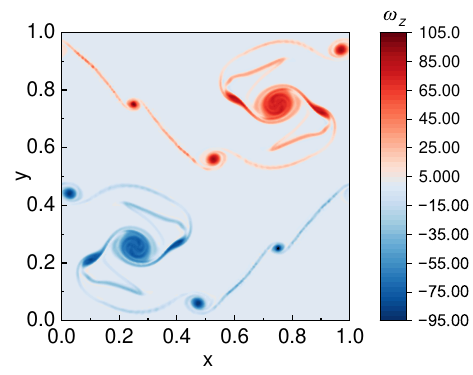}\par
\vspace{-2mm}
{\footnotesize\textbf{(i)} TENO5-LFV.}
\end{minipage}

\caption{Vorticity fields for the periodic double shear layer problem at $t=1.0$. The reference solution in (a) is
computed on a $1600\times1600$ grid using the classical fifth-order linear upwind scheme based on polynomial
reconstruction; all other results are computed on $320\times320$ grids. SC and MR denote selective shear-field centering
and multiresolution-based accuracy preservation, respectively. In the variants denoted ``Present with THINC'' and
``Present with van Leer TVD'' in (e) and (f), respectively, the WENO3-Z candidate for the acoustic fields is replaced by
THINC with $\beta_s=\ln 3$ and the van Leer TVD reconstruction, while all other components of the proposed scheme remain
unchanged.}
\label{fig:DSL320comparison}
\end{figure}

Figure~\ref{fig:DSL320comparison} compares the vorticity fields at $t=1$ on a $320\times320$ grid. The reference
solution is computed on a $1600\times1600$ grid using the classical fifth-order linear upwind scheme based on polynomial
reconstruction. The proposed scheme reproduces the primary vortices and thin vorticity filaments without visible
spurious vortices. Conventional $\mathrm{AIW_4T_2\text{-}BVD}$ produces small artificial roll-ups along the oblique
filaments and larger spurious vortices near the primary cores, distorting the overall pattern.

Present without MR also remains free of visible spurious vortices, whereas Present without SC develops small artificial
vortices along the oblique filaments. This comparison demonstrates the role of selective shear centering in suppressing
spurious filament vortices.

Figure~\ref{fig:DSL320comparison}(e) and (f) show the effects of changing the acoustic alternative candidate while
keeping all other components unchanged. Replacing WENO3-Z with mild THINC introduces small-scale perturbations along the
filaments, while van Leer TVD produces larger filament distortions and localized vorticity concentrations. WENO3-Z
avoids these disturbances and gives closer agreement with the reference vortex and filament structures.

WENO5-Z also produces spurious filament vortices. TENO5-LFV exhibits larger distortions resembling those of conventional
BVD, although the implementation used here applies central reconstruction in smooth regions of all fields. These
comparisons support the combined use of WENO3-Z in the acoustic BVD stage and selective shear centering to suppress
spurious vortices and filament distortions in this under-resolved flow.

\begin{figure}[pos=!htbp,abovecap=3pt,belowcap=2pt]
\centering

\begin{minipage}{0.31\textwidth}
\centering
\includegraphics[width=\linewidth,trim=0bp 1bp 0bp 2bp,clip]{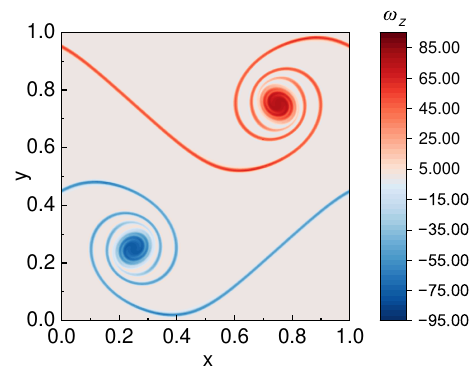}\par
\vspace{-2mm}
{\footnotesize\textbf{(a)} Present.}
\end{minipage}
\hfill
\begin{minipage}{0.31\textwidth}
\centering
\includegraphics[width=\linewidth,trim=0bp 1bp 0bp 2bp,clip]{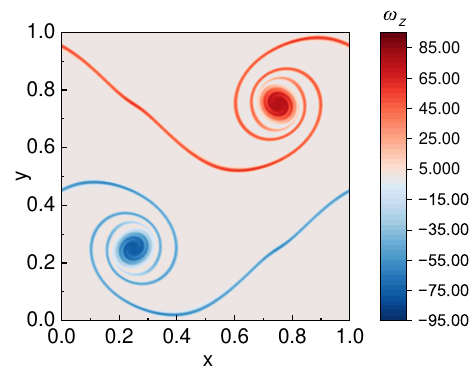}\par
\vspace{-2mm}
{\footnotesize\textbf{(b)} Present without SC.}
\end{minipage}
\hfill
\begin{minipage}{0.31\textwidth}
\centering
\includegraphics[width=\linewidth,trim=0bp 1bp 0bp 2bp,clip]{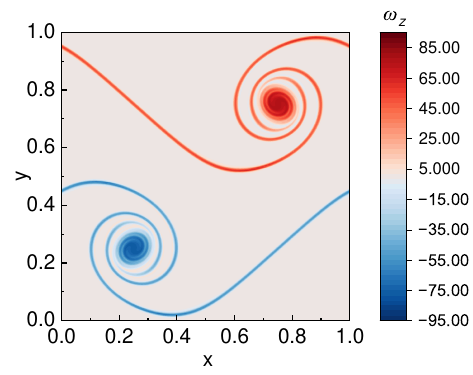}\par
\vspace{-2mm}
{\footnotesize\textbf{(c)} Present without MR.}
\end{minipage}

\medskip

\begin{minipage}{0.31\textwidth}
\centering
\includegraphics[width=\linewidth,trim=0bp 1bp 0bp 2bp,clip]{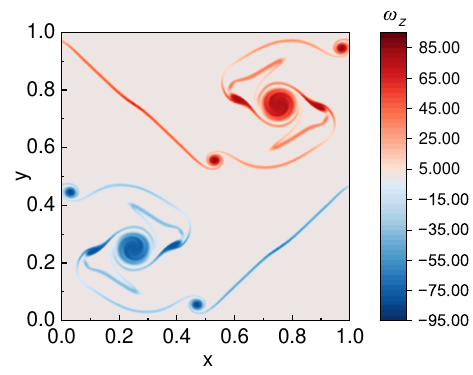}\par
\vspace{-2mm}
{\footnotesize\textbf{(d)} $\mathrm{AIW_4T_2\text{-}BVD}$.}
\end{minipage}
\hfill
\begin{minipage}{0.31\textwidth}
\centering
\includegraphics[width=\linewidth,trim=0bp 1bp 0bp 2bp,clip]{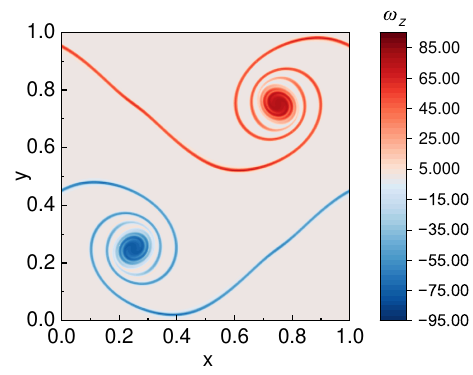}\par
\vspace{-2mm}
{\footnotesize\textbf{(e)} WENO5-Z.}
\end{minipage}
\hfill
\begin{minipage}{0.31\textwidth}
\centering
\includegraphics[width=\linewidth,trim=0bp 1bp 0bp 2bp,clip]{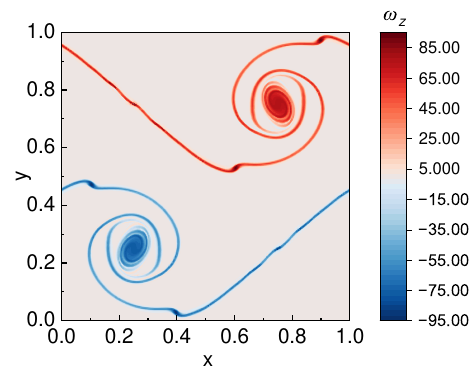}\par
\vspace{-2mm}
{\footnotesize\textbf{(f)} TENO5-LFV.}
\end{minipage}

\caption{Vorticity fields for the periodic double shear layer problem at $t=1.0$ on a $512\times512$ grid. SC and MR
denote selective shear-field centering and multiresolution-based accuracy preservation, respectively. The
$1600\times1600$ reference solution is shown in Fig.~\ref{fig:DSL320comparison}(a).}
\label{fig:DSL512comparison}
\end{figure}

Figure~\ref{fig:DSL512comparison} shows the results on the $512\times512$ grid. The proposed scheme and Present without
MR capture the primary vortices and thin filaments without visible spurious vortices. The artificial filament vortices
produced by Present without SC and WENO5-Z on the coarser grid disappear under refinement, although small oscillatory
distortions persist along the oblique filaments. Conventional BVD still produces several spurious vortices and
substantial distortion near the primary cores, while TENO5-LFV retains pronounced filament distortions. The proposed
scheme remains in close agreement with the reference solution on both grids. We note that both WA-5 and Wave-MP have
been reported to yield solutions without spurious vortices for this problem~\cite{Cham2025Central,Cham2026}.

\subsubsection{Rayleigh--Taylor instability}
\label{subsec:RTI}
The Rayleigh--Taylor instability deforms a contact discontinuity into mushroom-shaped structures with secondary
roll-ups~\cite{Xu2005RTI}. The computational domain is $\Omega=[0,0.25]\times[0,1]$, and the initial condition is given
by
\begin{equation}
(\rho,u,v,p)=
\begin{cases}
\bigl(2,\,0,\,-0.025c\cos(8\pi x),\,1+2y\bigr),
    & 0\leq y<\frac{1}{2},\\
\bigl(1,\,0,\,-0.025c\cos(8\pi x),\,y+\frac{3}{2}\bigr),
    & \frac{1}{2}\leq y\leq 1,
\end{cases}
\label{eq:RTI_initial}
\end{equation}
where $c=\sqrt{\gamma p/\rho}$ is the local initial sound speed and $\gamma=5/3$. A constant body acceleration of unit
magnitude acts in the positive $y$-direction. Accordingly, source terms $\rho$ and $\rho v$ are added to the right-hand
sides of the $y$-momentum and total-energy equations, respectively. Reflecting boundary conditions are imposed at $x=0$
and $x=0.25$. At the bottom and top boundaries, the primitive variables are fixed at $(\rho,u,v,p)=(2,0,0,1)$ and
$(1,0,0,2.5)$, respectively. The final simulation time is $t=1.95$.

\begin{figure}[pos=!htbp,abovecap=3pt,belowcap=2pt]
\centering

\begin{minipage}[t]{0.155\textwidth}
\centering
\includegraphics[width=\linewidth,trim=0bp 0bp 0bp 18bp,clip]{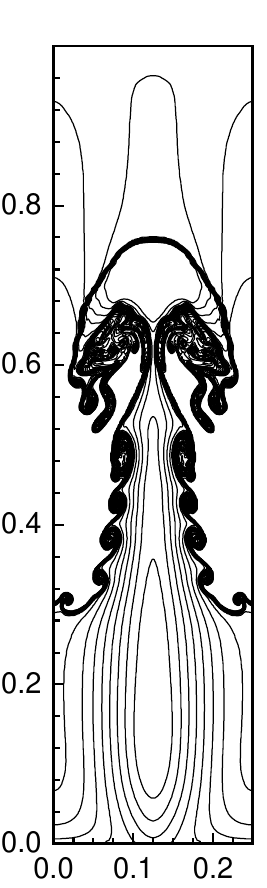}
\par\smallskip
{\scriptsize\shortstack[c]{
    {\fontsize{7}{8}\selectfont Present}\\
    \textbf{(a)}
}}
\end{minipage}%
\hfill
\begin{minipage}[t]{0.155\textwidth}
\centering
\includegraphics[width=\linewidth,trim=0bp 0bp 0bp 18bp,clip]{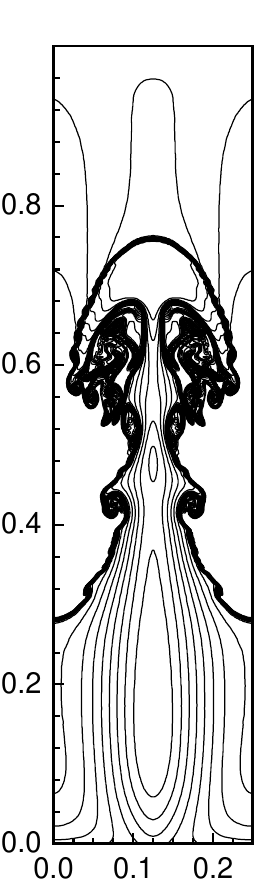}
\par\smallskip
{\scriptsize\shortstack[c]{
    {\fontsize{7}{8}\selectfont $\mathrm{AIW_4T_2\text{-}BVD}$}\\
    \textbf{(b)}
}}
\end{minipage}%
\hfill
\begin{minipage}[t]{0.155\textwidth}
\centering
\includegraphics[width=\linewidth,trim=0bp 0bp 0bp 18bp,clip]{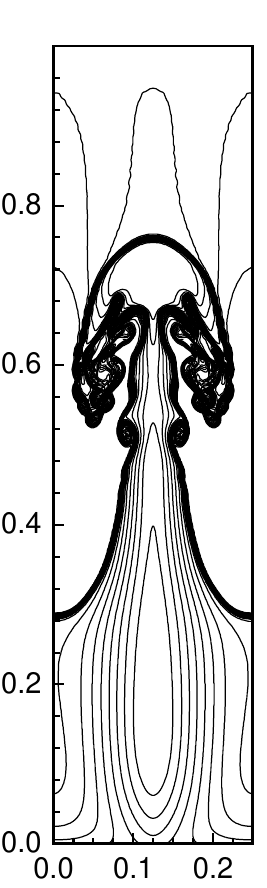}
\par\smallskip
{\scriptsize\shortstack[c]{
    {\fontsize{7}{8}\selectfont WENO5-Z}\\
    \textbf{(c)}
}}
\end{minipage}%
\hfill
\begin{minipage}[t]{0.155\textwidth}
\centering
\includegraphics[width=\linewidth,trim=0bp 0bp 0bp 18bp,clip]{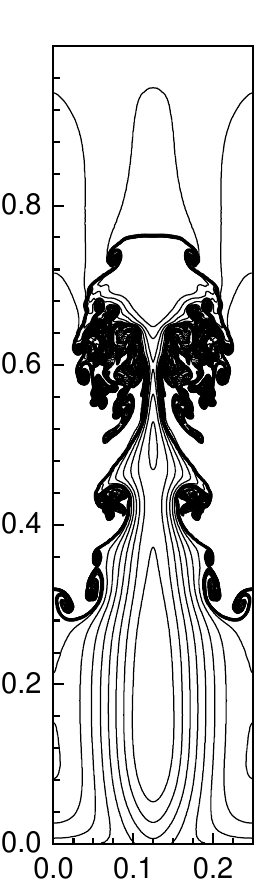}
\par\smallskip
{\scriptsize\shortstack[c]{
    {\fontsize{7}{8}\selectfont Present}\\
    \textbf{(d)}
}}
\end{minipage}%
\hfill
\begin{minipage}[t]{0.155\textwidth}
\centering
\includegraphics[width=\linewidth,trim=0bp 0bp 0bp 18bp,clip]{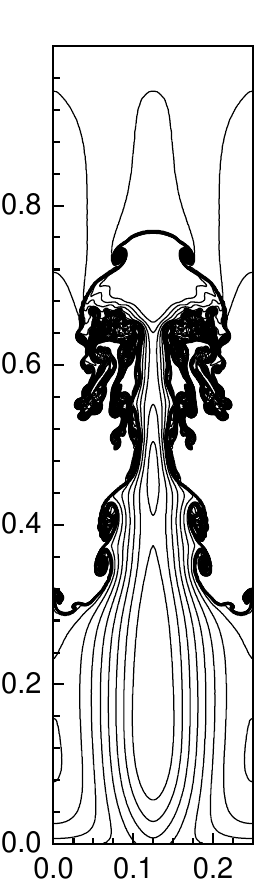}
\par\smallskip
{\scriptsize\shortstack[c]{
    {\fontsize{7}{8}\selectfont $\mathrm{AIW_4T_2\text{-}BVD}$}\\
    \textbf{(e)}
}}
\end{minipage}%
\hfill
\begin{minipage}[t]{0.155\textwidth}
\centering
\includegraphics[width=\linewidth,trim=0bp 0bp 0bp 18bp,clip]{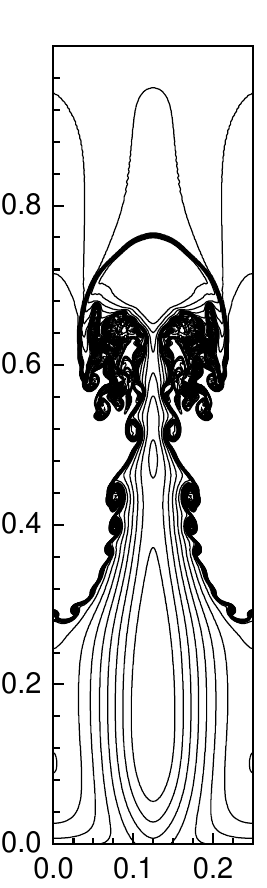}
\par\smallskip
{\scriptsize\shortstack[c]{
    {\fontsize{7}{8}\selectfont WENO5-Z}\\
    \textbf{(f)}
}}
\end{minipage}

\caption{Density contours for the Rayleigh--Taylor instability problem at $t=1.95$. (a)--(c) use a $128\times512$ grid,
while (d)--(f) use a $256\times1024$ grid. Thirty-two equally spaced density contours from $0.952269$ to $2.14589$ are
shown.}
\label{fig:RTIcomparison}
\end{figure}

Figure~\ref{fig:RTIcomparison} compares the density contours on the two grids. All three schemes capture the large-scale
contact deformation and mushroom-shaped structures. On the $128\times512$ grid, the proposed scheme maintains contact
transitions as sharp as those of conventional wavelet BVD, particularly beneath the mushroom caps, whereas the secondary
roll-ups are less distinct with WENO5-Z.

On the $256\times1024$ grid, the proposed scheme resolves finer secondary roll-ups beneath the caps and along the
stretched contact discontinuity than conventional BVD and WENO5-Z. It therefore improves the effective resolution of the
developing vortical structures while retaining sharp contact transitions. These inviscid structures are sensitive to
numerical dissipation~\cite{Xu2005RTI}, and their greater detail is consistent with weaker numerical damping.

\subsection{Strong shock interactions}
\label{subsec:shock_interactions}

Double Mach reflection and the two-dimensional Riemann problem contain interacting shocks, contacts, and developing slip
lines. The results on two grids are compared to assess the resolved slip-line structures and oscillations in the density
contours. Variants without MR or SC are compared to assess the effects of the two treatments on the numerical solutions
during strong wave interactions.

\subsubsection{Double Mach reflection}
\label{subsec:DMR}
Double Mach reflection~\cite{Woodward1984} tests robustness under strong shocks and the resolution of slip-line
structures. The computational domain is $\Omega=[0,4]\times[0,1]$. Initially, a right-moving Mach 10 shock intersects
the bottom boundary at $x=1/6$ and is inclined at $60^\circ$ to the $x$-axis. The initial primitive variables are
specified as
\begin{equation}
(\rho,u,v,p)
=
\begin{cases}
(1.4,\,0,\,0,\,1),
& y<\sqrt{3}\left(x-\dfrac{1}{6}\right),\\[1ex]
(8,\,4.125\sqrt{3},\,-4.125,\,116.5),
& \text{otherwise}.
\end{cases}
\label{eq:DMR_initial}
\end{equation}

A reflecting boundary condition is imposed along the bottom wall for $1/6\leq x\leq4$, while the exact post-shock state
is prescribed on the remaining segment, $0\leq x<1/6$. The post-shock state is also imposed at the left boundary, and an
outflow condition is applied at the right boundary. At the top boundary, the exact solution corresponding to the moving
Mach 10 shock is prescribed. The solution is computed to $t=0.2$ on the $1024\times256$ and $2048\times512$ uniform
grids. For this problem, numerical fluxes are evaluated using the HLL approximate Riemann solver~\cite{Toro2013} to
prevent carbuncle-type instability.

\begin{figure}[pos=!htbp,abovecap=3pt,belowcap=2pt]
\centering

\begin{minipage}[t]{0.31\textwidth}
\centering
\includegraphics[width=\linewidth,trim=0bp 0bp 0bp 12bp,clip]{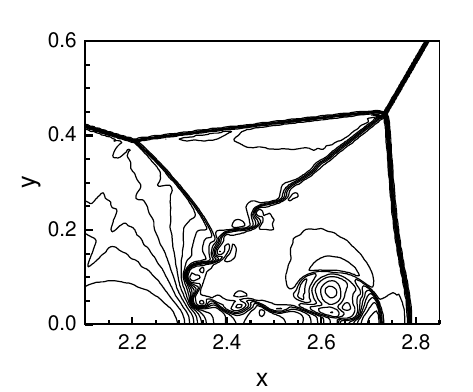}\par
\vspace{-2mm}
{\footnotesize\textbf{(a)} Present.}
\end{minipage}
\hfill
\begin{minipage}[t]{0.31\textwidth}
\centering
\includegraphics[width=\linewidth,trim=0bp 0bp 0bp 12bp,clip]{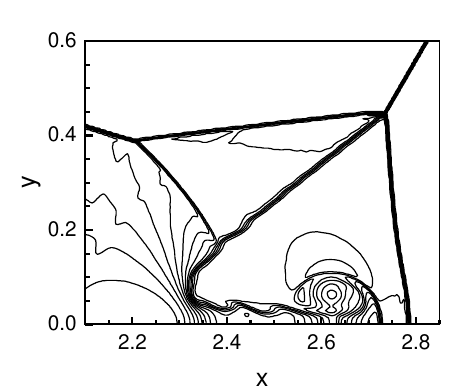}\par
\vspace{-2mm}
{\footnotesize\textbf{(b)} $\mathrm{AIW_4T_2\text{-}BVD}$.}
\end{minipage}
\hfill
\begin{minipage}[t]{0.31\textwidth}
\centering
\includegraphics[width=\linewidth,trim=0bp 0bp 0bp 12bp,clip]{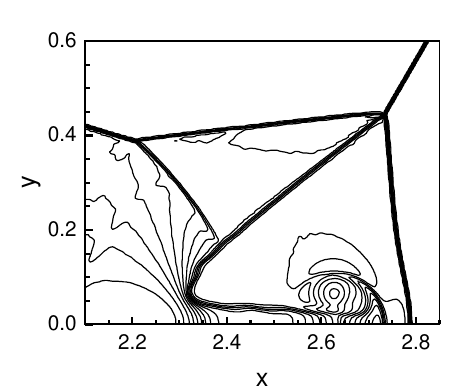}\par
\vspace{-2mm}
{\footnotesize\textbf{(c)} WENO5-Z.}
\end{minipage}

\vspace{0.3em}

\begin{minipage}[t]{0.31\textwidth}
\centering
\includegraphics[width=\linewidth,trim=0bp 0bp 0bp 12bp,clip]{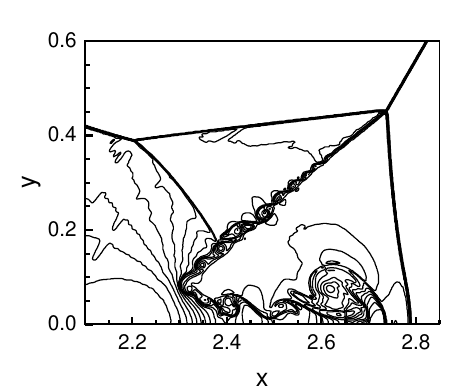}\par
\vspace{-2mm}
{\footnotesize\textbf{(d)} Present.}
\end{minipage}
\hfill
\begin{minipage}[t]{0.31\textwidth}
\centering
\includegraphics[width=\linewidth,trim=0bp 0bp 0bp 12bp,clip]{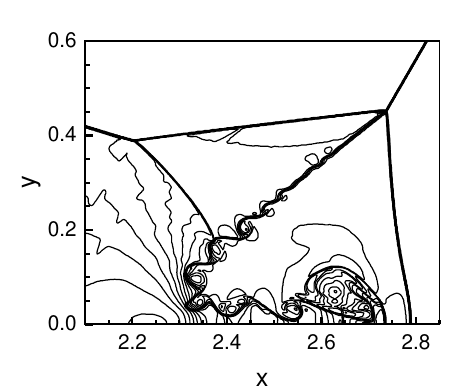}\par
\vspace{-2mm}
{\footnotesize\textbf{(e)} $\mathrm{AIW_4T_2\text{-}BVD}$.}
\end{minipage}
\hfill
\begin{minipage}[t]{0.31\textwidth}
\centering
\includegraphics[width=\linewidth,trim=0bp 0bp 0bp 12bp,clip]{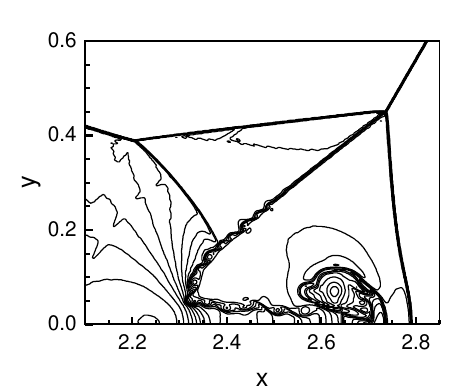}\par
\vspace{-2mm}
{\footnotesize\textbf{(f)} WENO5-Z.}
\end{minipage}

\caption{Enlarged density contours for the double Mach reflection problem at $t=0.2$. (a)--(c) use the $1024\times256$
grid, and (d)--(f) use the $2048\times512$ grid. Thirty equally spaced density contours from $1.887$ to $20.9$ are
shown.}
\label{fig:DMRcomparison}
\end{figure}

Figure~\ref{fig:DMRcomparison} compares the enlarged density contours near the slip line. All three schemes capture the
principal shock configuration. On the $1024\times256$ grid, the proposed scheme resolves several distinct slip-line
roll-ups that are less clearly developed in conventional $\mathrm{AIW_4T_2\text{-}BVD}$ and WENO5-Z.

On the $2048\times512$ grid, roll-ups become visible in all three solutions. Compared with conventional wavelet BVD and
WENO5-Z, the proposed scheme resolves finer and more clearly defined structures over a larger portion of the slip line.
These finer structures are consistent with weaker numerical damping of slip-line disturbances. The density contours also
remain tightly clustered across the slip line, indicating a sharp density transition. The proposed scheme thus retains
the contact-discontinuity resolution of conventional wavelet BVD while improving the effective resolution of the
developing slip-line structures.

\begin{figure}[pos=!htbp,abovecap=3pt,belowcap=2pt]
\centering

\begin{minipage}[t]{0.32\textwidth}
\centering
\includegraphics[width=\linewidth,trim=0bp 0bp 0bp 12bp,clip]{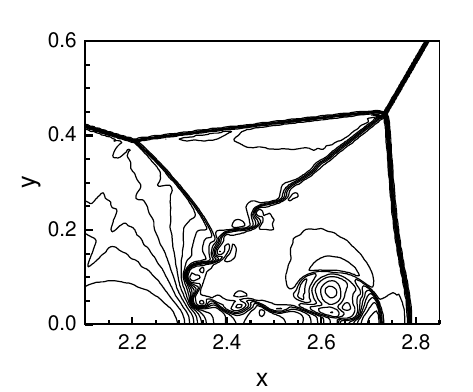}
\par\smallskip
{\scriptsize\textbf{(a)} Present}
\end{minipage}%
\hfill
\begin{minipage}[t]{0.32\textwidth}
\centering
\includegraphics[width=\linewidth,trim=0bp 0bp 0bp 12bp,clip]{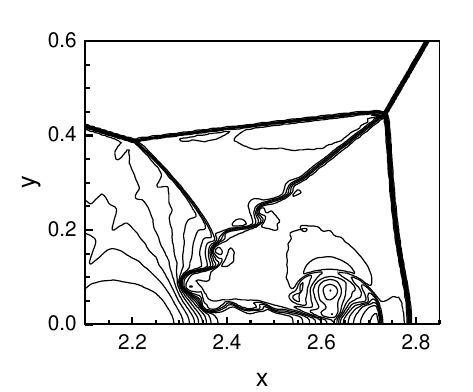}
\par\smallskip
{\scriptsize\textbf{(b)} Present without MR}
\end{minipage}%
\hfill
\begin{minipage}[t]{0.32\textwidth}
\centering
\includegraphics[width=\linewidth,trim=0bp 0bp 0bp 12bp,clip]{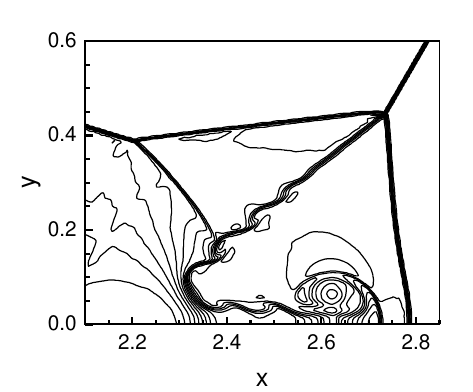}
\par\smallskip
{\scriptsize\textbf{(c)} Present without SC}
\end{minipage}

\caption{Comparison of enlarged density contours obtained with the present scheme and its variants without
multiresolution-based accuracy preservation (MR) and without selective shear-field centering (SC) for the double Mach
reflection problem at $t=0.2$ on a $1024\times256$ grid. The density contour levels are identical to those used in
Fig.~\ref{fig:DMRcomparison}.}
\label{fig:DMRVariants}
\end{figure}

Figure~\ref{fig:DMRVariants} compares the complete scheme with the variants without MR and without SC on the
$1024\times256$ grid. All three solutions show similar principal shock patterns and sharp contact transitions.
Differences are concentrated along the slip line. Removing MR produces localized changes, whereas removing SC leads to
less clearly developed secondary roll-ups, especially along the lower portion of the slip line. Selective shear
centering therefore has a more pronounced effect on the resolved slip-line structures than MR-based accuracy
preservation in this test.

\subsubsection{Two-dimensional Riemann problem}
\label{subsec:Rie3}
We consider configuration 3 of Lax and Liu~\cite{Lax1998RIE}, where four shocks interact and generate slip lines and
vortical structures. The computational domain is $\Omega=[0,1]\times[0,1]$. The initial condition is specified by
\begin{equation}
(\rho,u,v,p)
=
\begin{cases}
(1.5,\,0,\,0,\,1.5),
& x>0.5,\quad y>0.5,\\
(0.5323,\,1.206,\,0,\,0.3),
& x<0.5,\quad y>0.5,\\
(0.138,\,1.206,\,1.206,\,0.029),
& x<0.5,\quad y<0.5,\\
(0.5323,\,0,\,1.206,\,0.3),
& x>0.5,\quad y<0.5.
\end{cases}
\label{eq:Riemann3_initial}
\end{equation}
The solution is computed to $t=0.3$ on the $512\times512$ and $1024\times1024$ uniform grids. As in the double Mach
reflection test, numerical fluxes are evaluated using the HLL approximate Riemann solver~\cite{Toro2013}.

\begin{figure}[pos=p,abovecap=3pt,belowcap=2pt]
\centering

\def\RIEpanelwidth{0.31\textwidth}

\newcommand{\RIEimage}[1]{%
    \parbox[c]{\RIEpanelwidth}{%
        \includegraphics[width=\linewidth,trim=0bp 1bp 0bp 14bp,clip]{#1}%
    }%
}

\begin{tabular}{
    @{}l
    @{\hspace{0.8em}}c
    @{\hspace{0.03\textwidth}}c
    @{}
}
& $512\times512$ & $1024\times1024$ \\[0.3em]

{\footnotesize Present}
& \RIEimage{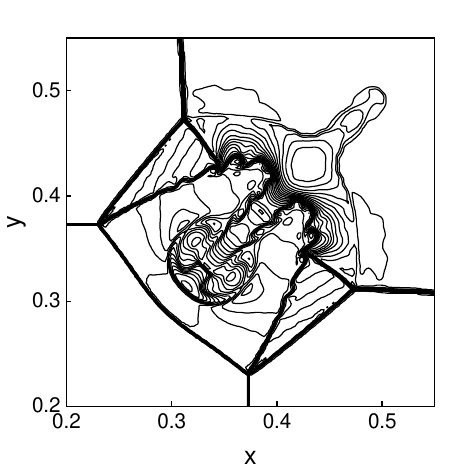}
& \RIEimage{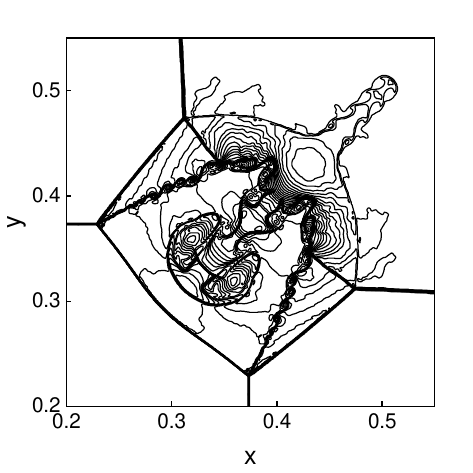}
\\[0.3em]

{\footnotesize $\mathrm{AIW_4T_2\text{-}BVD}$}
& \RIEimage{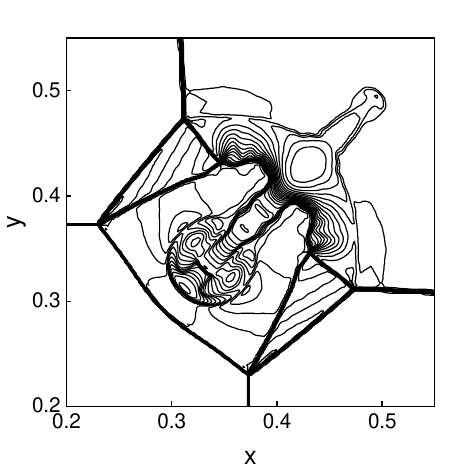}
& \RIEimage{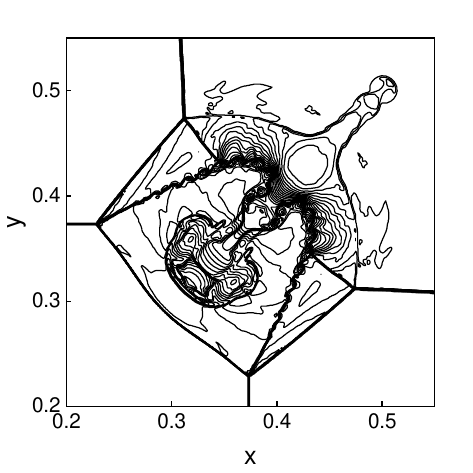}
\\[0.3em]

{\footnotesize WENO5-Z}
& \RIEimage{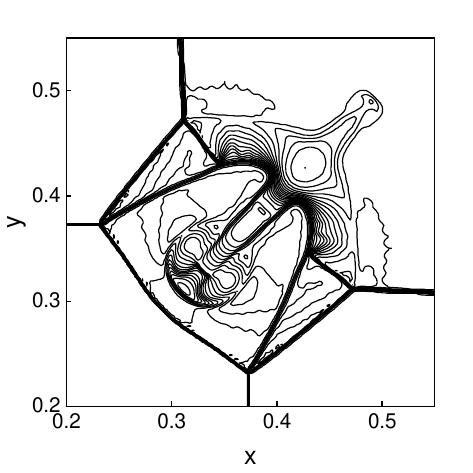}
& \RIEimage{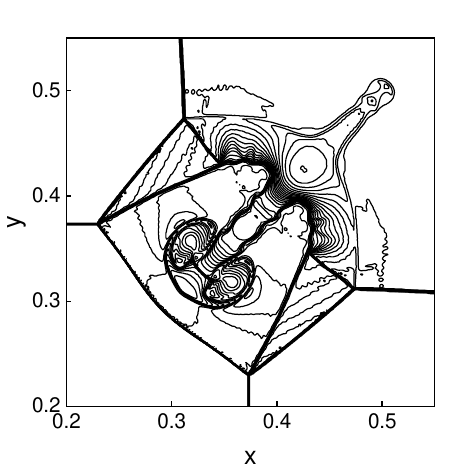}
\\[0.3em]

{\footnotesize TENO5-LFV}
& \RIEimage{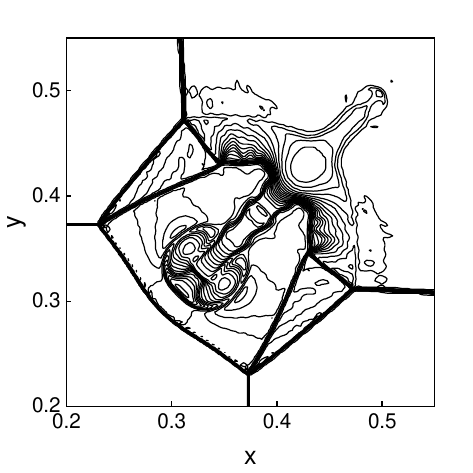}
& \RIEimage{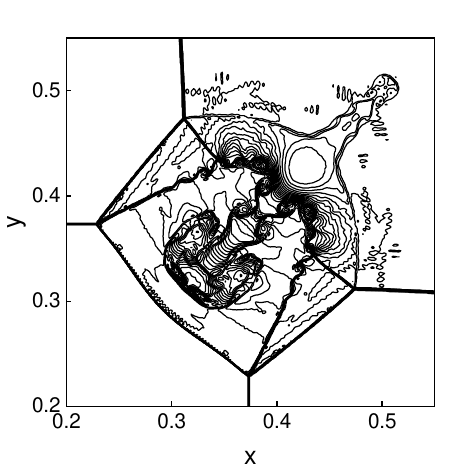}

\end{tabular}

\caption{Enlarged density contours for the two-dimensional Riemann
problem corresponding to configuration 3 at $t=0.3$.
The left and right image columns use the $512\times512$ and
$1024\times1024$ grids, respectively.
Thirty-two equally spaced density contours from $0.135$ to $1.75$
are shown.}
\label{fig:Riemann3comparison}
\end{figure}

Figure~\ref{fig:Riemann3comparison} compares the enlarged density contours at $t=0.3$. All four schemes capture the main
wave-interaction pattern. On the $512\times512$ grid, the proposed scheme resolves distinct roll-ups along the curved
slip lines and in the central interaction region. These structures are less clearly developed in conventional
$\mathrm{AIW_4T_2\text{-}BVD}$, WENO5-Z, and TENO5-LFV.

On the $1024\times1024$ grid, additional roll-ups are visible in all four solutions. The proposed scheme resolves more
small-scale roll-ups along the slip lines than the other three schemes, particularly along the slip-line segments
extending from the leftmost and lowermost wave-intersection points toward the central region. This enhanced small-scale
resolution is consistent with weaker numerical damping of slip-line disturbances. TENO5-LFV also produces well-developed
vortical structures, but exhibits more pronounced small-scale oscillations in the density contours outside the main
roll-up regions. The proposed solution maintains tightly clustered density contours across the slip lines, indicating
limited numerical smearing of the contact discontinuities.

\begin{figure}[pos=!htbp,abovecap=3pt,belowcap=2pt]
\centering

\begin{minipage}[t]{0.32\textwidth}
\centering
\includegraphics[width=\linewidth,trim=0bp 1bp 0bp 14bp,clip]{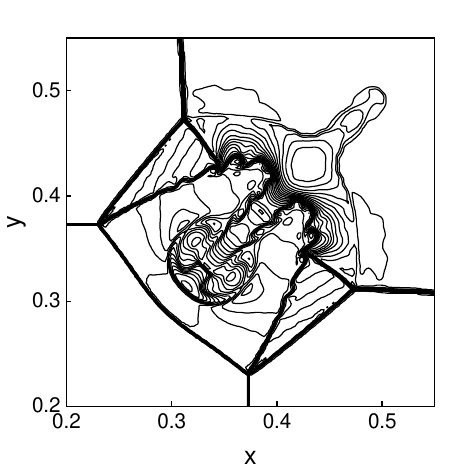}
\par\smallskip
{\scriptsize\textbf{(a)} Present}
\end{minipage}%
\hfill
\begin{minipage}[t]{0.32\textwidth}
\centering
\includegraphics[width=\linewidth,trim=0bp 1bp 0bp 14bp,clip]{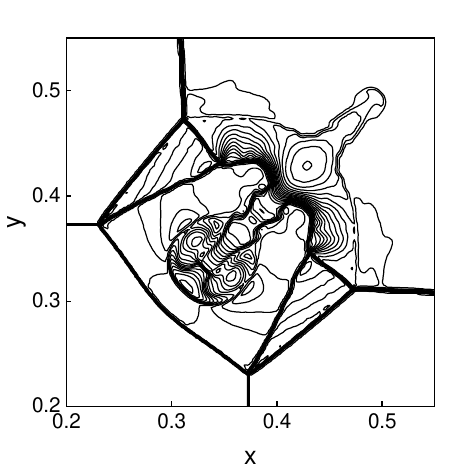}
\par\smallskip
{\scriptsize\textbf{(b)} Present without MR}
\end{minipage}%
\hfill
\begin{minipage}[t]{0.32\textwidth}
\centering
\includegraphics[width=\linewidth,trim=0bp 1bp 0bp 14bp,clip]{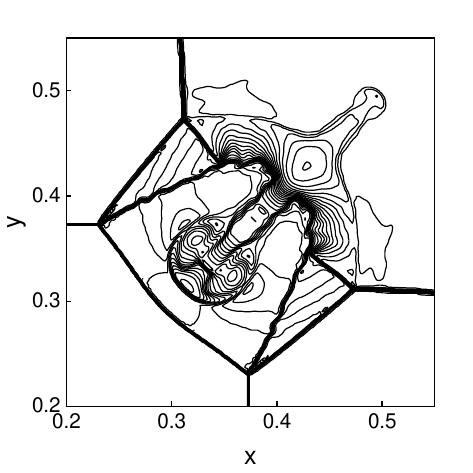}
\par\smallskip
{\scriptsize\textbf{(c)} Present without SC}
\end{minipage}

\caption{Comparison of enlarged density contours obtained with the present scheme and its variants without
multiresolution-based accuracy preservation (MR) and without selective shear-field centering (SC) for the
two-dimensional Riemann problem corresponding to configuration~3 at $t=0.3$ on a $512\times512$ grid. The density
contour levels are identical to those used in Fig.~\ref{fig:Riemann3comparison}.}
\label{fig:Riemann3Variants}
\end{figure}

Figure~\ref{fig:Riemann3Variants} compares the complete scheme with its variants on the $512\times512$ grid. All three
solutions show similar shock configurations and sharp contact transitions. Without MR, the small-scale roll-ups along
the curved slip lines are less clearly defined. Without SC, the vortical structures in the central interaction region
are less developed. The effect of MR-based accuracy preservation is more evident here than in double Mach reflection.
The two treatments improve the resolution of the developing vortical structures while retaining sharp discontinuities.

\subsection{Sensitivity to the multiresolution parameters}
\label{subsec:MR_parameter_sensitivity}

We examine the sensitivity of the proposed scheme to the magnitude coefficient $C_{\mathrm{MR}}$ and reference decay
order $r_{\mathrm{MR}}$ in Eq.~\eqref{eq:MR_detection}. All nine combinations of $C_{\mathrm{MR}}\in\{1/16,1,16\}$ and
$r_{\mathrm{MR}}\in\{2,3,4\}$ are tested. The three reference decay orders correspond to interlevel decay factors of
$1/4$, $1/8$, and $1/16$, respectively. The default combination is $(C_{\mathrm{MR}},r_{\mathrm{MR}})=(1,3)$. All other
numerical settings remain unchanged from the corresponding benchmark calculations.

For the isentropic vortex problem, the density errors obtained with $C_{\mathrm{MR}}=1$ and $16$ match those of Present
linear at the reported precision on all tested grids and for all three values of $r_{\mathrm{MR}}$. These results are
therefore omitted from Table~\ref{tab:ISV_MR_sensitivity}. With $C_{\mathrm{MR}}=1/16$, small differences occur only on
the $40\times40$ grid: the $L^1$ errors increase by approximately 2.8\%--3.3\%, while the $L^\infty$ errors decrease by
2.5\%--3.2\% relative to Present linear. All nine combinations match the Present linear errors at the reported precision
on the tested grids from $80\times80$ to $320\times320$.

\begin{table}[pos=!htbp,abovecap=3pt,belowcap=2pt]
\centering
\small
\caption{Density errors for the isentropic vortex problem at $t=2.0$ on the $40\times40$ and $80\times80$ grids. Results
are shown for the linear-reconstruction counterpart and the three parameter combinations with $C_{\mathrm{MR}}=1/16$.
The omitted combinations agree with the linear counterpart at the reported precision. On grids of $80\times80$ and
finer, all tested combinations recover the error levels of the linear counterpart.} 
\label{tab:ISV_MR_sensitivity}

\begin{tabular*}{0.95\textwidth}
{@{\extracolsep{\fill}}cccccc@{}}
\toprule
& & \multicolumn{2}{c}{$40\times40$}
  & \multicolumn{2}{c}{$80\times80$} \\
\cmidrule(lr){3-4}
\cmidrule(lr){5-6}
$C_{\mathrm{MR}}$ & $r_{\mathrm{MR}}$
& $L^\infty$ error & $L^1$ error
& $L^\infty$ error & $L^1$ error \\
\midrule
\multicolumn{2}{c}{Present linear}
& $3.012\times10^{-3}$ & $2.622\times10^{-2}$
& $6.428\times10^{-4}$ & $5.999\times10^{-3}$ \\
\midrule
\multirow{3}{*}{$1/16$}
& $2$
& $2.936\times10^{-3}$ & $2.695\times10^{-2}$
& $6.428\times10^{-4}$ & $5.999\times10^{-3}$ \\
& $3$
& $2.916\times10^{-3}$ & $2.701\times10^{-2}$
& $6.428\times10^{-4}$ & $5.999\times10^{-3}$ \\
& $4$
& $2.917\times10^{-3}$ & $2.708\times10^{-2}$
& $6.428\times10^{-4}$ & $5.999\times10^{-3}$ \\
\bottomrule
\end{tabular*}
\end{table}

\begin{figure}[pos=!htbp,abovecap=3pt,belowcap=2pt]
\centering

\begin{minipage}{0.48\textwidth}
\centering
\includegraphics[width=\linewidth,trim=0bp 0bp 0bp 7bp,clip]{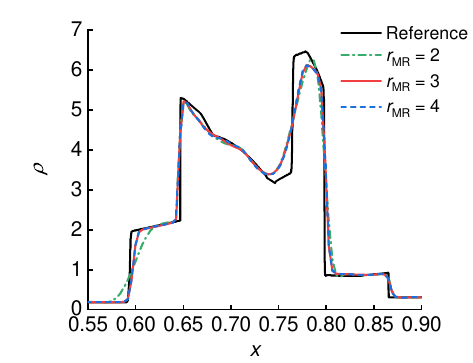}\par
\vspace{-2mm}
{\footnotesize\textbf{(a)} $N_x=256$.}
\end{minipage}
\hfill
\begin{minipage}{0.48\textwidth}
\centering
\includegraphics[width=\linewidth,trim=0bp 0bp 0bp 7bp,clip]{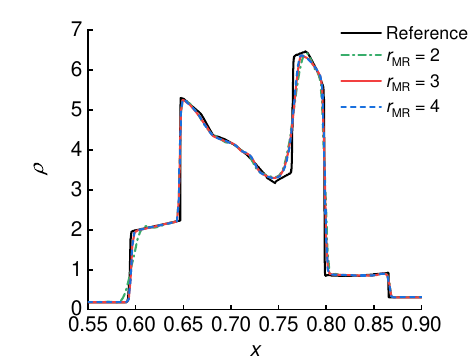}\par
\vspace{-2mm}
{\footnotesize\textbf{(b)} $N_x=512$.}
\end{minipage}

\caption{Enlarged density profiles for the two interacting blast wave problem at $t=0.038$ with
$r_{\mathrm{MR}}=2$, $3$, and $4$. For each fixed $r_{\mathrm{MR}}$, the profiles obtained with
$C_{\mathrm{MR}}=1/16$, $1$, and $16$ nearly overlap; only those for $C_{\mathrm{MR}}=1$ are plotted.
The reference solution is computed using WENO5-JS on a uniform grid with $16384$ cells.}
\label{fig:TBWMRsensitivity}
\end{figure}

For the two interacting blast wave problem, all nine parameter combinations complete the calculations on both grids,
supporting robustness over the tested range. For each fixed $r_{\mathrm{MR}}$, the profiles obtained with the three
values of $C_{\mathrm{MR}}$ nearly overlap. Figure~\ref{fig:TBWMRsensitivity} therefore shows only the results for
$C_{\mathrm{MR}}=1$. The contact discontinuity near $x=0.60$ is more smeared with $r_{\mathrm{MR}}=2$, whereas
$r_{\mathrm{MR}}=3$ and $4$ give closely agreeing profiles with sharper transitions.

Table~\ref{tab:TBW_MR_contact_cells} quantifies contact resolution using the same counting criterion as in
Table~\ref{tab:TBW_contact_cells}. On both grids, nine cells fall within the prescribed density range for
$r_{\mathrm{MR}}=2$, compared with two for $r_{\mathrm{MR}}=3$ or $4$. These counts are unchanged across the three
values of $C_{\mathrm{MR}}$. Increasing $r_{\mathrm{MR}}$ makes the decay condition less restrictive. When the magnitude
condition also holds, BVD comparisons may therefore initiate over a wider range of interlevel decay rates, consistent
with the sharper contacts obtained for $r_{\mathrm{MR}}=3$ and $4$.

Within the tested parameter range, the vortex and blast wave results support the default choice
$(C_{\mathrm{MR}},r_{\mathrm{MR}})=(1,3)$ for preserving smooth-region accuracy while retaining sharp
contact-discontinuity resolution.

\begin{table}[pos=!htbp,abovecap=3pt,belowcap=2pt]
\centering
\small
\caption{Cell counts within 5\%--95\% of the reference density jump across the contact discontinuity near $x=0.60$ for
the two interacting blast wave problem at $t=0.038$, obtained with different multiresolution parameter combinations. }
\label{tab:TBW_MR_contact_cells}
\begin{tabular}{cccc}
\toprule
$r_{\mathrm{MR}}$ & $C_{\mathrm{MR}}$ & $N_x=256$ & $N_x=512$ \\
\midrule
2 & $1/16,\ 1,\ 16$ & 9 & 9 \\
3 & $1/16,\ 1,\ 16$ & 2 & 2 \\
4 & $1/16,\ 1,\ 16$ & 2 & 2 \\
\bottomrule
\end{tabular}
\end{table}

\section{Conclusions}
\label{sec:conclusions}

The wavelet-based BVD framework developed here maintains accuracy in smooth regions, captures discontinuities sharply,
and improves shear-layer resolution in compressible flows. The interface-state error decomposition shows that TBV
reflects jumps between reconstructed states while leaving the mean of the two reconstruction errors at each interface
unconstrained. A scalar numerical flux expansion shows how this mean error contributes to the flux error.
Counterexamples combining THINC with either wavelet or polynomial reconstruction show that smaller TBV can favor less
accurate reconstructions in smooth regions. The independent MR criterion uses a grid-dependent magnitude threshold for
detail coefficients and an interlevel decay condition to constrain where BVD comparisons are initiated. For exact cell
averages on smooth supports, a bound on the detail coefficients provides a sufficient condition for the preliminary MR
indicator to remain inactive. An estimate involving the variation of the second derivative clarifies the role of the
magnitude coefficient under the scaling used here.

Fourth-order average-interpolating wavelet upwind reconstruction serves as the common high-order candidate. In the
acoustic fields, a single BVD stage uses WENO3-Z as the nonoscillatory alternative. In the contact and shear fields, the
first and second BVD stages use mild and sharp THINC candidates, respectively, to capture the corresponding
discontinuities sharply. To better resolve vortical structures in shear layers, the method centers the shear-field
interface states only when both adjacent cells retain the wavelet candidate after final BVD selection. If either cell
selects THINC, both BVD-selected interface states are retained. The MR criterion and the centering rule require no
wave-family-specific physical sensors.

The scheme recovers the accuracy of its linear counterparts in smooth flows while retaining the ability of conventional
wavelet BVD to capture contact discontinuities sharply. For the nonlinear one-dimensional simple wave, the scheme
achieves fourth-order convergence. Controlled double-shear-layer comparisons show that the WENO3-Z acoustic candidate
and selective shear-field centering both contribute to suppressing spurious vortices. The scheme incorporating this
centering strategy retains sharp, nonoscillatory resolution of shear discontinuities. In double Mach reflection and the
two-dimensional Riemann problem, the scheme resolves finer slip-line roll-ups than conventional wavelet BVD and WENO5-Z,
demonstrating higher effective resolution of small-scale flow structures. For these two problems, comparisons of the
full scheme with two variants that separately omit MR-based accuracy preservation and selective shear-field centering
show that both treatments contribute to resolving small-scale vortical structures.

\printcredits

\section*{Acknowledgements}
This work was supported by the National Natural Science Foundation of China (Key Program, Grant No. 12532010) and
Fundamental and Interdisciplinary Disciplines Breakthrough Plan of the Ministry of Education of China (Grant No.
JYB2025XDXM105).

\section*{Data availability}
Data will be made available on request.

\section*{Declaration of competing interest}
The authors declare that they have no known competing financial interests or personal relationships that could have
appeared to influence the work reported in this paper.

\appendix
\section{Smooth-data and curvature bounds for the $N=5$ detail operator}
\label{app:detail_analysis}

This appendix derives the detail-coefficient bounds for the symmetric $N=5$ conservative prediction operator used
to interpret the MR magnitude threshold. The analysis assumes exact
cell averages on uniform interior cells. For a characteristic component, the projection row is held fixed over the
entire support. Let $\Delta=2h_J$ be the parent-cell width and $x_m$ its center. Define the averaging operator
\begin{equation}
\mathcal A_{r,s}f
=\frac1{s\Delta}
\int_{x_m+(r-s/2)\Delta}^{x_m+(r+s/2)\Delta}f(x)\,\mathrm{d}x.
\end{equation}
The linear detail operator $D_\Delta$ returns the signed left-child detail coefficient in
Eq.~\eqref{eq:MR_wavelet_coefficient}:
\begin{equation}
\begin{aligned}
D_\Delta f={}&\mathcal A_{-1/4,1/2}f-\mathcal A_{0,1}f
-\frac{22}{128}(\mathcal A_{-1,1}f-\mathcal A_{1,1}f)\\
&+\frac3{128}(\mathcal A_{-2,1}f-\mathcal A_{2,1}f).
\end{aligned}
\label{eq:app_detail_operator}
\end{equation}
For this fixed cell and parent width, $D_\Delta$ is a linear functional of $f$ with support
$S_m=[x_m-5\Delta/2,x_m+5\Delta/2]$. Conservative prediction makes the right-child detail coefficient the negative
of the left-child coefficient. Both children therefore satisfy the same magnitude bounds.

\subsection{Smooth-data bound}
\label{app:detail_smooth_proof}

For $p_n(x)=(x-x_m)^n$, direct integration gives
\begin{equation}
D_\Delta p_n=0\quad(n=0,1,2,3,4),
\qquad D_\Delta p_5=-\frac{75}{64}\Delta^5.
\label{eq:app_moments}
\end{equation}
Consequently, for $f\in C^5$ near $x_m$,
\begin{equation}
D_\Delta f=-\frac5{512}\Delta^5f^{(5)}(x_m)+o(\Delta^5).
\label{eq:app_smooth_expansion}
\end{equation}
For a bound valid for $f\in W^{5,\infty}(S_m)$, use the Peano kernel
$P_5(t)=D_1[(\,\cdot-t)_+^4/4!]$, where $D_1$ is the unit-width operator centered at zero and
$z_+=\max(z,0)$. Direct evaluation gives
\begin{equation}
P_5(t)=
\frac{-150(1/2-|t|)_+^5+25(3/2-|t|)_+^5-3(5/2-|t|)_+^5}{15360}.
\label{eq:app_peano5}
\end{equation}
For $0\le t<3/2$, the ratio $(3/2-t)/(5/2-t)$ is at most $3/5$, and $25(3/5)^5<3$. The positive term in the kernel is
therefore smaller than the magnitude of the last negative term, while the first term is nonpositive. For $3/2\le
t\le5/2$, only the last term can be nonzero. Hence $P_5\le0$ over the support. Its polynomial moment gives $\int
P_5(t)\,\mathrm{d}t=-5/512$. Since the kernel has one sign, $\|P_5\|_1=5/512$. The Peano representation then yields
\begin{equation}
\begin{aligned}
D_\Delta f
&=\Delta^5\int_{-5/2}^{5/2}P_5(t)f^{(5)}(x_m+\Delta t)\,\mathrm{d}t,\\
|D_\Delta f|
&\le\frac5{512}\Delta^5\|f^{(5)}\|_{L^\infty(S_m)}.
\end{aligned}
\label{eq:app_peano5_bound}
\end{equation}
Using $\Delta=2h_J$ gives Eq.~\eqref{eq:detail_smooth_bound} and the nonactivation condition in
Proposition~\ref{prop:MR_smooth}.

\subsection{Bound based on the variation of the second derivative}
\label{app:curvature_bound}

The second-order Peano kernel is $P_2(t)=D_1[(\,\cdot-t)_+]$. To evaluate its norm, introduce
\begin{equation}
K(t)=D_1[(\,\cdot-t)_+^2/2]
=\frac{-150(1/2-|t|)_+^3+25(3/2-|t|)_+^3-3(5/2-|t|)_+^3}{768}.
\label{eq:app_curvature_auxiliary}
\end{equation}
Differentiating $K$ gives $P_2(t)=-K'(t)$, with $K(0)=25/1024$ and $K(t)=0$ for $|t|\ge5/2$. Because $D_1$ annihilates
quadratic polynomials, the kernel satisfies $\int P_2(t)\,\mathrm{d}t=0$. We may therefore subtract any constant $c$
from the second derivative in the Peano representation. For $f\in W^{2,\infty}(S_m)$,
\begin{equation}
D_\Delta f
=\Delta^2\int_{-5/2}^{5/2}P_2(t)[f''(x_m+\Delta t)-c]\,\mathrm{d}t.
\label{eq:app_peano2}
\end{equation}
Choose $c$ as the midpoint of the essential range of $f''$. Then the magnitude of $f''-c$ is at most
$\kappa_{2,m}/2$, which gives $|D_\Delta f|\le\Delta^2\|P_2\|_1\kappa_{2,m}/2$.
To evaluate $\|P_2\|_1$, note that $K$ decreases from $K(0)$ to a minimum on the positive half-axis and then increases
to zero. The minimum occurs at
\begin{equation}
t_{\min}=\frac32-\frac{\sqrt3}{5-\sqrt3},
\qquad K(t_{\min})=-\frac{25}{256(5-\sqrt3)^2}.
\end{equation}
Since $P_2=-K'$ and $K$ is an even function, the total variation of $K$ gives
\begin{equation}
\|P_2\|_1
=2[K(0)-2K(t_{\min})]
=\frac{25}{512}+\frac{25}{64(5-\sqrt3)^2}.
\label{eq:app_peano2_norm}
\end{equation}
Using $\Delta=2h_J$ gives Eq.~\eqref{eq:detail_curvature_bound}, with
\begin{equation}
C_2=\frac{25}{256}+\frac{25}{32(5-\sqrt3)^2}\approx0.17081048.
\end{equation}
If $f''$ is continuous, its range over a shrinking support tends to zero. Thus $\kappa_{2,m}\to0$ and the bound gives
$|D_\Delta f|/h_J^2\to0$. The reverse inference is not valid: a small detail coefficient may also result from polynomial
reproduction or cancellation and does not, by itself, imply a small variation of $f''$.

\bibliographystyle{cas-model2-nums}
\bibliography{references}

\end{document}